\documentclass[11pt, a4paper]{article}
\usepackage{jheparxiv}
\usepackage[utf8]{inputenc}
\usepackage{amsmath}
\usepackage{amsfonts}
\usepackage{amssymb}
\usepackage{latexsym}
\usepackage{mathrsfs}
\usepackage{braket}		
\usepackage{graphicx}
\usepackage{color}
\usepackage{xcolor}
\usepackage{slashed}
\usepackage{twistor}
\usepackage[all]{xy}
\usepackage{tikz-cd}
\usepackage{mathtools}
\usepackage{tikzit, tikz, tikzscale}
\usetikzlibrary{arrows.meta,decorations.markings}
\notoc

\newcommand{\rg}{\mathrm{g}}

\renewcommand{\d}{\mathrm{d}}

\newcommand{\msf}[1]{\mathsf{#1}}

\renewcommand{\d}{\text{d}}

\title{Gauge theory and the MHV formalism in AdS}

\author[a]{Tim Adamo,}
\author[b]{Jeffrey Opreij,}
\author[b]{David Skinner}
\author[a]{\& Iustin Surubaru}

\affiliation[a]{School of Mathematics and Maxwell Institute for Mathematical Sciences \\
        University of Edinburgh, EH9 3FD, United Kingdom}
        
\affiliation[b]{Department of Applied Mathematics \& Theoretical Physics \\
        University of Cambridge, CB3 0WA, United Kingdom}

\emailAdd{t.adamo@ed.ac.uk}
\emailAdd{jejjo2@cam.ac.uk}
\emailAdd{d.b.skinner@damtp.cam.ac.uk}
\emailAdd{iustin.surubaru@ed.ac.uk}

\abstract{In Minkowski space, the famous Parke-Taylor formula for maximally helicity violating (MHV) tree-amplitudes of Yang-Mills theory signals many surprising properties of the theory, including its perturbative expansion around the self-dual sector with an incredibly simple set of Feynman rules consisting only of MHV vertices and scalar propagators. However, Yang-Mills theory with standard boundary conditions in (anti-)de Sitter space does not admit a perturbative expansion around self-duality, and consequently there is nothing like a Parke-Taylor formula or MHV rules. In this paper, we consider a chiral gauge theory in AdS$_4$ with non-standard boundary conditions that enable an expansion around the self-dual sector. Remarkably, the MHV boundary correlators of this theory have a compact Parke-Taylor form at all multiplicities, and generic tree-level correlators are constructed by sewing these together with simple MHV rules in AdS. Furthermore, all tree-level boundary correlators of Yang-Mills theory with ordinary Dirichlet boundary conditions can be recovered algorithmically from the correlators of this chiral theory.}

\begin{document}

\maketitle
\clearpage

\section{Introduction}

One of the most inspirational results in the study of scattering amplitudes is the Parke-Taylor formula~\cite{Parke:1986gb}
\begin{equation}
\label{PTamp}
\cA^{\text{MHV}}_{n} = \delta^4\!\left(\sum_{i=1}^{n} p_i\right) \frac{\langle rs\rangle^4}{\langle12\rangle\langle23\rangle\cdots\langle n1\rangle}\,,
\end{equation}
describing the colour-ordered contribution to tree-level scattering of two negative (labeled $r$ and $s$) and $n-2$ positive helicity gluons in Yang-Mills theory on four-dimensional Minkowski space. For many years, it has been a talisman whose form promises us that flat space amplitudes can be much simpler than their Feynman diagram representation suggests, and challenges us to extend this simplicity beyond the MHV sector.

By contrast, in AdS$_4$ no explicit $n$-point formula for amplitudes (or boundary correlation functions) in Yang-Mills theory is currently known. Classically, Yang-Mills theory is conformally invariant. The Poincar{\'e} patch of (Euclidean) AdS$_4$ is conformally equivalent to $\mathbb{R}^4_+ = \{(z,\mathbf{y})\in\mathbb{R}^4 \,|\, z>0\}$, so one might naively hope that the MHV tree-amplitude of Yang-Mills in AdS$_4$ is obtained by simply replacing the 4-momentum conserving $\delta$-functions in~\eqref{PTamp} by $(1/E) \,\delta^3(\sum \mathbf{p}_i)$, with the factor $1/E$ coming from integrating over the half-space for $E=\sum_i |\mathbf{p}_i|$. 

With standard Dirichlet boundary conditions on the gauge field, this naive expectation is simply wrong. On AdS$_4$ or $\mathbb{R}^4_+$ we must use a Dirichlet propagator rather than the Feynman propagator, and every vertex in each Yang-Mills Feynman diagram contributing to the MHV tree is integrated over the half-space. As is well-known~\cite{Raju:2012zs,Arkani-Hamed:2015bza,Arkani-Hamed:2018kmz}, these effects lead to further terms that are subleading as the total energy $E\to0$, but contain poles in the energies of subsets of particles.

Nonetheless, there is reason to be optimistic that AdS Yang-Mills amplitudes may yet reveal a hidden simplicity. Recursion relations for amplitudes in AdS that are similar to BCFW recursion in flat space have been explored~\cite{Raju:2010by,Raju:2012zr}; versions of double copy and colour-kinematics duality hold~\cite{Farrow:2018yni,Lipstein:2019mpu,Armstrong:2020woi,Alday:2021odx,Zhou:2021gnu,Diwakar:2021juk,Alday:2022lkk,Herderschee:2022ntr,Cheung:2022pdk,Drummond:2022dxd,Lee:2022fgr,Mei:2023jkb,Liang:2023zxo,CarrilloGonzalez:2026phk}; AdS amplitudes display many of the same features in (appropriately taken) soft limits~\cite{Chowdhury:2024wwe} and cuts~\cite{Benincasa:2020aoj,He:2026bwn} as their flat-space cousins; many of the useful variables for flat space amplitudes, including 2-spinors, twistors, Grassmannians and polytopes, can also be used in AdS~\cite{Maldacena:2011nz,Adamo:2013tja,Adamo:2015ina,Nagaraj:2018nxq,Arkani-Hamed:2017fdk,Baumann:2020dch,Baumann:2024ttn,CarrilloGonzalez:2025qjk,Bala:2026hdm,Bala:2026bdx,Bala:2026lvw,Bala:2026jsj,Arundine:2026fbr,Arundine:2026myr}; and AdS amplitudes can even be written recursively in terms of flat space amplitudes~\cite{Gomez:2026yno}. Most pertinent to this paper, there has been much recent progress in understanding self-dual Yang-Mills theory in AdS$_4$~\cite{Skvortsov:2026dru,Skvortsov:2026gtq,Heuveline:2026knw,Gomez:2026wqt}.

\medskip

In flat space, the reason tree-level MHV amplitudes take such a remarkably simple form is because they are a perturbation of the self-dual theory, which is (classically) integrable~\cite{Ward:1977ta,Belavin:1978pa}. Integrability implies the self-dual theory has no tree amplitudes\footnote{At least with generic kinematics; see~\cite{Guevara:2026qzd}.}, so the MHV amplitudes can have no multi-particle cuts, leading to the simple form~\eqref{PTamp}. To exhibit this expansion around the self-dual (sd) sector, it is helpful to write the Yang-Mills action in Chalmers-Siegel form~\cite{Chalmers:1996rq} 
\be\label{Ch-Si1}
S[A,B]=\int\tr\!\left(B\wedge F^-\right) +\frac{\rg^{2}}{2}\int\tr\!\left(B\wedge B\right)\,,
\ee
where $B$ is an auxiliary anti-self-dual (asd) 2-form valued in the Lie algebra of the gauge group, $F^-$ is the asd part of $F=\d A + A\wedge A$, the usual curvature of the YM connection, and $\rg$ is the dimensionless coupling constant. Integrating out $B$ gives the action
\be\label{YMact}
S[A]=-\frac{1}{2\rg^2}\int\tr\!\left(F^-\wedge F^-\right)  = \frac{1}{4\rg^2}\int\tr\!\left(F\wedge *F\right) - \frac{1}{4\rg^2}\int \tr\!\left(F\wedge F\right)\,,
\ee
so that in flat space, the Chalmers-Siegel action is perturbatively equivalent to Yang-Mills. 

The advantage of working with~\eqref{Ch-Si1} is that when $\rg=0$, $B$ becomes a Lagrange multiplier imposing the self-dual Yang-Mills (sdYM) equations $F^-=0$. We can thus expand around this integrable sector by treating $\rg^2\int\tr(B\wedge B)$ as a quadratic vertex; an $n$-particle tree-level Feynman diagram involving $k+1$ such vertices (and any number of $BAA$ vertices from the self-dual theory) contributes to the N$^k$MHV amplitude. In fact, either by working on twistor space~\cite{Mason:2005zm,Boels:2007qn,Adamo:2011cb} or by means of non-local field redefinitions on spacetime~\cite{Gorsky:2005sf,Mansfield:2005yd}, one may eliminate the $BAA$ vertex of the self-dual theory at the expense of `dressing' the $B^2$ vertex into an infinite series of arbitrary-valence MHV vertices that take the form of off-shell continuations of the Parke-Taylor amplitude. This underpins the MHV formalism~\cite{Cachazo:2004kj,Brandhuber:2004yw}, in which gluon amplitudes are expressed in a simplified set of Feynman rules that join such off-shell MHV vertices with scalar propagators. 

\medskip

This presents a puzzle. In the MHV formalism, the MHV tree-amplitude comes from a \emph{single} $n$-valent vertex, evaluated on $n$ external momentum eigenstates and integrated over flat space. Since this involves no propagators, if we could work in the MHV formalism on AdS, we should expect to find the MHV amplitude is indeed obtained by the naive replacement $\delta(\sum p_i)\longrightarrow (1/E)\,\delta^3(\sum \mathbf{p}_i)$. However, it is apparent from direct calculation -- for instance, of the 4-gluon amplitude in AdS~\cite{Raju:2012zs,Armstrong:2023phb} -- that tree-level YM amplitudes in AdS do not take this simple form for the MHV sector.

There is no problem with using the Chalmers-Siegel action in AdS. Given arbitrary data $a$ for the gauge field on $\partial\overline{\text{AdS}}$ (and placing no restriction on the boundary value of $B$), there is no obstruction to finding fields $(A,B)$ in the bulk which obey the equations of motion
\[
    F^- = -\rg^2 B\,,\qquad \d_AB =0
\]
such that $A|_{\partial\overline{\text{AdS}}}=a$. Furthermore, we can again integrate out $B$ to reach~\eqref{YMact} without performing any integrations by parts. It is true that on AdS the $\int\tr(F\wedge F)$ term in~\eqref{YMact} affects the 2- and 3-point functions~\cite{Witten:2003ya,Maldacena:2011nz,Closset:2012vp}. However, with standard Dirichlet boundary conditions on the gauge field, this term does not contribute to any $n$-point function with $n>3$. Since the 2- and 3-point functions in Yang-Mills on AdS are already well-known (e.g., ~\cite{Maldacena:2002vr,Maldacena:2011nz}), in this paper we will mostly be concerned with $n>3$-point functions, where the Chalmers-Siegel action gives the same results as the standard Yang-Mills action. 

The problem is that in AdS$_4$ (or any manifold with boundary) Yang-Mills theory does \emph{not} admit a perturbative expansion around the self-dual sector if one imposes standard Dirichlet boundary conditions on the gauge field. To understand this, consider the Chern-Simons functional CS$[a]$ on the boundary. If the boundary value $a$ of the gauge field can be chosen arbitrarily, then we can make CS$[a]$ take any real value. For example, suppose we choose $a = \alpha \msf{t}$ where $\msf{t}$ is a fixed element of the Lie algebra with $\tr(\msf{t}^2)=1$, and $\alpha$ is a boundary 1-form obeying $*_3\d\alpha = \lambda\,\alpha$ for some constant $\lambda\in\R$. Then CS$[a] = \lambda\, \|\alpha\|^2$, whose sign depends on the sign of $\lambda$ and whose magnitude depends on the boundary $L^2$-norm of $\alpha$. Completing $a$ to an arbitrary (regular, but off-shell) gauge field $A$ in the bulk yields the identity
\[
    \text{CS}[a] = \int\tr(F\wedge F) = \|F^+\|^2- \|F^-\|^2\,,
\]
in terms of bulk $L^2$-norms of the sd and asd curvatures. 

Thus, starting from any Dirichlet data for which CS$[a]<0$, we cannot hope to construct a bulk extension (whose curvature has finite $L^2$-norm) which obeys the equation of motion $F^-=0$ of the self-dual theory. On the inflationary patch of dS, the corresponding statement is that arbitrary Dirichlet data $a$ at the end of inflation $\tau=0$ cannot be continued to a self-dual solution in the bulk which limits to the Bunch-Davies vacuum as $\tau\to-\infty$. 

Perturbatively, this means that there is no good $BA$-propagator for the self-dual theory which obeys Dirichlet boundary conditions on $A$. Since Dirichlet boundary conditions prevent us from perturbing around the self-dual sector, it is unsurprising that YM amplitudes in AdS$_4$ are complicated (relative to the Parke-Taylor formula) in every helicity sector (cf.~\cite{Gomez:2026wqt,He:2026aow}). That Dirichlet boundary conditions are problematic here should be no surprise: sdYM is an inherently chiral theory, and boundary conditions in chiral theories are always subtle.

In this paper, inspired in part by the results of~\cite{Skvortsov:2026dru,Skvortsov:2026gtq} and~\cite{Heuveline:2026knw}, we give new non-local boundary conditions that \emph{are} compatible with an expansion around the self-dual theory. The virtue of these non-standard boundary conditions is that we obtain a clean MHV formalism for Yang-Mills AdS amplitudes (or the coefficients of the `wavefunction of the universe' in cosmology). We present the required boundary conditions in Section~\ref{sec:AltBC}. These are closely related to the non-local Atiyah-Patodi-Singer boundary conditions for chiral differential operators on manifolds with boundary~\cite{AtiyahPatodiSinger1975}. However, in the non-linear theory, the APS boundary conditions still lead to non-trivial scattering in the sd theory, and we must find a suitable non-linear modification of the APS conditions which removes these amplitudes. We explicitly construct this non-linear polarization of the phase space to all orders in perturbation theory (around the trivial solution) in lightcone gauge.  The polarisation is constructed in terms of Wilson loops on totally null, anti-self-dual two-planes, which have a close connection with twistor theory. While we work entirely on spacetime in this paper, in fact the resulting boundary conditions have a very natural origin in twistor space~\cite{Adamo:2027toappear}, as we will show in upcoming work. 

\medskip

Readers who are primarily interested in the MHV rules in AdS can skip directly to  Section~\ref{sec:FeynmanRules}, where we give the external states, the bulk-to-bulk propagator and bulk-to-boundary propagators that are compatible with these boundary conditions. If, as usual in flat space, one wishes to take the external state to be a linear superposition of single-particle (boundary-) momentum eigenstates, these boundary conditions can be viewed as providing a new series of $n$-valent boundary vertices through which the linear external states may interact before propagating into the bulk. We claim that, with these boundary conditions, the (colour-ordered) MHV amplitude is indeed given by
\be\label{PTAdS}
\mathcal{A}^{\text{MHV}}_n = \frac{1}{E}\,\delta^3\!\left(\sum_{i=1}^{n} \mathbf{q}_i\right)\frac{\la r^+s^+\ra^4}{\la1^+2^+\ra\la2^+3^+\ra\cdots\la n^+1^+\ra}
\ee
for a specific choice $|i^+\ra$ of the momentum spinors which we explain below. In Section~\ref{sec:Sewing} we provide a simple MHV diagram formalism and give explicit expressions for all $n$-particle NMHV tree-amplitudes, explaining how to generalise this to all N$^k$MHV tree-amplitudes. Finally, in Section~\ref{sec:Back2Dirichlet} we show how the usual $n>3$-particle AdS Yang-Mills amplitudes with standard Dirichlet boundary conditions can be recovered -- algorithmically -- from the amplitudes obtained by expanding around the sd sector.

\medskip

\paragraph{Note added:} While preparing this work for publication, the authors of~\cite{Huang:2026} made us aware of their work, which has overlap with the results presented here. We thank them for offering to coordinate arXiv submission.


\section{Alternative Boundary Conditions}
\label{sec:AltBC}

Our starting point is the following question: is there a choice of boundary conditions which \emph{does} allow for an expansion around the self-dual sector, and for which the $n$-point tree-level MHV amplitudes in AdS \emph{are} simple? In AdS, significant care is required to ensure that the correct degrees of freedom are specified on the boundary, especially if we wish to perturb around the self-dual sector. If we polarise the boundary degrees of freedom in such a way that we select regular solutions of the non-linear bulk equations of motion, the Parke-Taylor MHV amplitude will emerge naturally.

To achieve this, let us first fix some conventions: we work in the Poincar\'e coordinate patch of Euclidean AdS$_4$; by conformal invariance, this is equivalent to considering our theory on the half-space $\R^{4}_+=\{(z,\mathbf{y})\in\R^4|z>0\}$, with the conformal boundary at $z=0$. Let $n_{\al \dal}$ be the normal to the radial slices $\Sigma_z = \{x^{\al \dal} = (z, \mathbf y) \,|\, \mathbf y \in \R^3\}$, normalised so that $n_{\al \dal} n^{\al \dal} =1$ and $z = x^{\al \dal} n_{\al\dal}$. Let $a=A|_{z=0}$ be the boundary value of the gauge field and $b=*_{3}B|_{z=0}$ be the 1-form dual to the boundary value of $B$.  


\subsection{Failures of naive boundary polarisations}

Varying the self-dual action
\be\label{eq:S_sd}
S_{\text{sd}}[A,B]=\int_{\mathbb{R}^4_+}\tr\!\left(B\wedge F^-\right),
\ee
gives 
\begin{equation}
    \delta S_{\text{sd}}[A,B] = \int_{\mathbb{R}^4_+} \tr(\delta B\wedge F^-) - \tr(\d_AB\wedge \delta A) + \int\limits_{z=0} \tr(b \wedge *_3\delta a)\,.
\end{equation}
When the bulk equations of motion hold, to have a good variational principle one must impose boundary conditions such that 
\be\label{pre-symp0}
\Theta_0 = \int_{z=0}\tr(b\wedge *_3\delta a)\,, 
\ee
either vanishes or else can be canceled by modifying the action $S_{\text{sd}}$ by a term living purely on the boundary.

It is well-known that neither of the standard Dirichlet or Neumann choices leads to a well-posed boundary problem in this chiral, first-order theory (cf., \cite{Skvortsov:2026dru,Skvortsov:2026gtq,Heuveline:2026knw}). Neumann boundary conditions set $b=0$ on the boundary, whereupon the only solution to the first-order bulk equation $\d_AB=0$ is $B=0$ everywhere. Meanwhile, the gauge field is left unconstrained and there are infinitely many solutions to $F^-=0$ that are regular throughout $\mathbb{R}_+^4$. On the other hand, as explained in the introduction, Dirichlet boundary conditions in which a generic prescribed value for $a$ is fixed are incompatible with self-duality in the bulk. Even if we manage to choose $a$ so that it is the boundary value of a self-dual $A$, there are then infinitely many solutions to $\d_AB=0$ with no further prescription on the boundary behaviour of $B$. 

The situation is similar to seeking functions $f$ and $g$ which are respectively holomorphic and anti-holomorphic throughout the unit disc $|w|<1$ in the complex plane: one cannot do this if the boundary value of either $f$ or $g$ is fixed\footnote{In fact, this analogy becomes much more precise in twistor space.}. Having a boundary value problem with either no solutions or an infinite-dimensional space of solutions means we cannot hope to have a good MHV perturbation theory upon restoring the $\int \tr(B^2)$ vertex in the Chalmers-Siegel action. We have either over-constrained or else not properly specified what exactly we are perturbing around.

\medskip

At the linearised level, the correct boundary conditions were first introduced by Atiyah-Patodi-Singer~\cite{AtiyahPatodiSinger1975} and have recently been investigated in a context very close to ours by~\cite{Skvortsov:2026dru,Skvortsov:2026gtq}. The idea is to specify the boundary values of the `positive helicity part' of $a$ and the `negative helicity part' of $b$. These parts, defined below, have the property that they source fields which decay as exponentially as one moves into the bulk. 

It is simplest to describe the APS boundary conditions by first working with the abelian theory. In the momentum space of the $\mathbb{R}^3$ boundary we can decompose\footnote{We abuse notation slightly by denoting the Fourier modes by $a(\mathbf{q})$ and $b(\mathbf{q})$ rather than $\tilde{a}(\mathbf{q})$ and $\tilde{b}(\mathbf{q})$; dropping the tildes avoids cluttering many later expressions. Whether the boundary field or its Fourier transform is meant should be clear from the context.}
\be
    a(\mathbf{q}) = a_L(\mathbf{q}) + \mathfrak a^{+}(\mathbf{q}) + \mathfrak{a}^-(\mathbf{q})\,,
\ee
where $a_L = \mathbf{q}\, (\mathbf{q}\cdot a)/\mathbf{q}^2$ is the longitudinal part of $a$ and $\mathfrak{a}_\pm$ are defined as $\mathfrak{a}^\pm = \Pi^\pm a$ in terms of the projection operators
\be
    \Pi^\pm_{ij} = \frac{1}{2}\left(\delta_{ij}- \frac{\mathbf{q}_i\,\mathbf{q}_j}{k^2} \mp \im\, \frac{\epsilon_{ijk}\,\mathbf{q}^k}{k}\right)\,,
\ee
where $k=|\mathbf{q}|$. These operators are easily checked to obey $(\Pi^\pm)^2=\Pi^\pm$, $\Pi^\pm\Pi^\mp=0$ and $\Pi^\pm(\mathbf{q})=0$ so that the projectors annihilate pure gauge modes. We can remove the longitudinal component by working in Coulomb gauge where $\mathbf{q}\cdot a=0$. 

Now consider the bulk fields sourced by $\mathfrak{a}^\pm$. Let us write $A(z,\mathbf{y}) = A_z\, \d z + a(z,\mathbf{y})$, separating out the radial component. If we demand this bulk field obeys Coulomb gauge on every constant $z$ slice, then for a decaying field $A_z$ is at most constant and the abelian self-duality condition $F^-=0$ becomes
\be
\label{evolution}
    \partial_z a(z) = -\nabla \times a(z)\,,
\ee
where $\nabla \times $ is the usual curl on $\mathbb{R}^3$. This is an evolution equation for the behaviour of $a(z)$ in the bulk. With initial data $\mathfrak{a}^\pm$ on $z=0$ it has solution
\be\label{eq:linear}
a(z,\mathbf{q}) = \mathfrak{a}^+(\mathbf{q})\,e^{-k\,z} + \mathfrak{a}^-(\mathbf{q})\,e^{+k\,z}\,,
\ee
in the momentum space of each slice. Consequently, to have a normalizable bulk solution we must demand that our boundary data has $\mathfrak{a}^-=0$. If $\mathfrak{a}^-=0$ then
\[
\|F\|^2_{L^2} = \int |\mathbf{q}|\,|\mathfrak{a}^+(\mathbf{q})|^2\,\d^3\mathbf{q} \,,
\]
so that the bulk solution is normalizable when the boundary data obeys $\|\mathfrak{a}^+\|<\infty$ and $\|\nabla \mathfrak{a}^+\|<\infty$ in the boundary $L^2$-norm.

A similar story holds for the $B$-field, but with a crucial difference as to which helicity term should be retained. Here the restriction of the bulk equation of motion $\d_AB=0$ to the boundary becomes the Gauss law constraint\footnote{The restriction of a self-dual 2-form to the boundary is just a generic 2-form, so the bulk equation $F^-=0$ itself imposes no restriction on $a$.} $\d^\dagger_a b=0$, which in the abelian theory is simply $\nabla\cdot b=0$. This constraint is canonically conjugate to the fact that gauge transformations allowed us to remove the longitudinal part of $a$. When $b$ obeys the Gauss law it can again be decomposed in momentum space as $b =\mathfrak{b}^+ + \mathfrak{b}^-$, where $\mathfrak{b}^\pm = \Pi^\pm b$ as before. The bulk field can be written as $B=  \d z\wedge b(z) + *_3 b(z)$ in terms of a 1-form $b(z)$ pointing along $\mathbb{R}^3$, where the same 1-form governs both the radial and transverse directions because $B$ was defined to be an anti-self-dual 2-form. The abelian bulk equation $\d B=0$ becomes the evolution equation
\be 
    \partial_z b(z) = +\,\nabla\times b(z)\,,
\ee
together with the Gauss law constraint $\nabla\cdot b(z)=0$ on each slice. The unique solution with boundary data $\mathfrak{b}^\pm$ is now
\be
    b(z,\mathbf{q}) = \mathfrak{b}^+(\mathbf{q})\,e^{+k\,z} + \mathfrak{b}^-(\mathbf{q})\,e^{-k\,z}\,,
\ee
so that normalizable solutions require $\mathfrak{b}^+=0$ (and $\int |\mathfrak{b}^-(\mathbf{q})|^2 / |\mathbf{q}| \,\d^3\mathbf{q} < \infty$). 

\medskip

A useful, equivalent way to think of this is to complete the 3-momentum $\mathbf{q}$ to a null\footnote{We work in Euclidean signature, so null 4-momenta are complex.} 4-momentum, which may be done in either of the two ways $p_\mu^\pm(\mathbf{q}) = (\pm \im k,\mathbf{q})$. Note that $p^{\pm}(\mathbf{q}) = -p^{\mp}(-\mathbf{q})$. Since $p^\pm$ are both null, they can each be decomposed in terms of spinors as
\begin{equation}\label{kappadef}
    p_{\al \dal}^{\pm}(\mathbf{q}) = \pm \im k\, n_{\al\dal} + \sqrt 2 \,\mathbf{q}_{\al\beta}\, n^{\beta}{}_{\dal}
    = \tilde \kappa^{\pm}_{\dal}(\mathbf{q})\,\kappa^{\pm}_{\al}(\mathbf{q}) \,,
\end{equation}
where $n$ is the unit normal to the spatial slice and $\mathbf{q}_{\alpha\beta}=\mathbf{q}_{(\alpha\beta)}$ encodes the 3-momentum as a symmetric bispinor. Explicitly, if $\mathbf{q}= k (\cos\phi\sin\theta, \sin\phi\sin\theta,\cos\theta)$ in standard polar coordinates, one has
\be
\label{kappaexplicit}
    \kappa^+_\al(\mathbf{q}) = \begin{pmatrix}
        \cos\frac{\theta}{2} \\
        e^{-\im\phi}\sin\frac{\theta}{2}
    \end{pmatrix}\,,
    \qquad
    \kappa^-_{\alpha}(\mathbf{q}) = 
    \begin{pmatrix}
        -e^{\im\phi}\sin\frac{\theta}{2}\\
        \cos\frac{\theta}{2}        
    \end{pmatrix}
\ee
where we fix the normalisation by $\hat\kappa^+=\kappa^-$ with $\la \kappa^+ \kappa^-\ra = 1$.
In terms of these spinors,
\begin{equation}
        \mathfrak a^{\pm}_{(\al\beta)}(\mathbf q)= \la\kappa^\pm|a(\mathbf q)|\kappa^\pm\ra\,\kappa^{\mp}_{ \al}\kappa^{\mp}_{\beta}
    \,,\qquad\mathfrak b^{\pm}_{(\al\beta)} (\mathbf q)= \la \kappa^\pm|b(\mathbf q)|\kappa^\pm\ra \,\kappa^{\mp}_{ \al}\kappa^{\mp}_{\beta}\,,
\end{equation}
so that $\mathfrak{a}^+$ has polarization vector $\kappa^-\kappa^-$ whilst $\mathfrak{b}^-$ has polarization vector $\kappa^+\kappa^+$. 

\medskip

In the non-abelian theory, the simple projections $\Pi^\pm(a)$ are no longer gauge invariant. APS overcome this by applying $\Pi^\pm$ not to $a$ directly, but to an $a$ which has \emph{already} been put in Coulomb gauge. That is, we should construct a boundary gauge transform
\[
a \mapsto a^h = h^{-1}\d h + h^{-1}ah\,, \qquad b\mapsto b^h = h^{-1}bh
\]
such that $\d^\dagger a^h=0$. The required gauge transform $h[a]$ will be a non-local function of our initial choice of $a$ and is unique provided $a$ is sufficiently close to 0 (avoiding instantons, Gribov copies, etc.). Then one defines $\mathfrak{a}^\pm = \Pi^\pm(a^h)$ and $\mathfrak{b}^\pm=\Pi^\pm(b^h)$. These definitions are invariant under all boundary gauge transforms which become the identity as $|\mathbf{y}|\to\infty$, and transform covariantly under constant (global) `gauge' transformations.  

Since $a^h$ is by definition transverse, we have $a^h=\mathfrak{a}^++\mathfrak{a}^-$ exactly. Similarly, one can decompose $b^h =\d\psi + \mathfrak{b}^++\mathfrak{b}^-$ where $\psi$ is fixed by the Gauss law. Upon varying the self-dual action, the on-shell boundary term is
\be
   \delta S_{\text{sd}}|_{\text{on-shell}} = \int_{\mathbb{R}^3}\tr(b\wedge *_3\, \delta a) = \int_{\mathbb{R}^3} \tr(b^h\wedge *_3\,\delta a^h) =\int_{\mathbb{R}^3}\tr(\mathfrak{b}^+\cdot\delta\mathfrak{a}^+ + \mathfrak{b}^-\cdot \delta\mathfrak{a}^-)\,\d^3\mathbf{y}\,,
\ee
since with $a^h$ in Coulomb gauge, the term involving $\psi$ decouples. This shows that $\mathfrak{b}^\pm$ is canonically conjugate to $\mathfrak{a}^\pm$.

As in the abelian theory, APS boundary conditions prescribe the boundary values of $\mathfrak{a}^+$ and $\mathfrak{b}^-$ as sources. If we modify the self-dual action by
a boundary term,
\be
\label{SDact+bdry}
S_{\text{sd}}'[A,B] = \int_{\mathbb{R}^4_+}\tr(B\wedge F^-) - \int\limits_{z=0}\tr(\mathfrak{b}^-\cdot\mathfrak{a}^-)\,\d^3\mathbf{y}\,,
\ee
the on-shell variation becomes
\be
\delta S'_{\text{sd}}|_{\text{on-shell}} = \int_{\mathbb{R}^3}\tr(\mathfrak{b}^+\delta \mathfrak{a}^+ - \mathfrak{a}^-\delta\mathfrak{b}^-)\,\d^3\mathbf{y}\,,
\ee
so that the APS choice is obtained from a variational principle. Note that since $\mathfrak{a}^\pm$ and $\mathfrak{b}^\pm$ were defined in terms of Fourier components of the Coulomb gauge fields, the boundary term in~\eqref{SDact+bdry} is non-local. There is then a unique solution to the bulk equations $F^-(A)=0$ and $\d_AB=0$ that is: \emph{i}) sourced by the prescribed values of $(\mathfrak{a}^+,\mathfrak{b}^-)$ on the boundary, and \emph{ii}) normalisable in the sense $\|F\|^2_{L^2}+\|B\|^2_{L^2}<\infty$. Notice that regularity is imposed \emph{in addition} to the APS conditions. Thus, the APS conditions give a gauge-invariant way to work with similar conditions in the non-abelian theory as in the abelian theory.

\medskip

Nonetheless, for our purposes, the APS boundary conditions are unsatisfactory. The problem comes from the fact that the non-linear bulk equations generate non-trivial responses $(\mathfrak{a}^-, \mathfrak{b}^+)$ which depend on the prescribed sources in a highly non-trivial way. Explicitly, the non-linear evolution equations
\be\label{nonAb-evolution}
\partial_z a(z) = -(\nabla\times a) -\frac{1}{2}[a\times a] + \partial A_z + [a,A_z]
\ee
which replace~\eqref{evolution} imply a response
\be
\mathfrak{a}^- = \int_0^\infty \d z\, e^{-z|\nabla|}\Pi^-(N(a(z))\,,
\ee
where $N(a(z))$ is $\frac{1}{2}[a\times a] - [a,A_z]$ projected onto its transverse part, and where $A_z$ solves $\d^\dagger \d_aA_z = [a_i,(\nabla\times a)_i]$. We will see later that this response (and a similar response for $\mathfrak{b}^+)$ are related to the boundary vertices we add in Section~\ref{sec:bdry_vertices}. This issue did not arise in the abelian theory.

This is problematic for us because, since we have a prescribed, non-zero value for $\mathfrak{b}^-$ and the bulk eom generate a non-zero response $\mathfrak{a}^-$, the on-shell action 
\be
    S'_{\text{sd}}|_{\text{on-shell}} = -\int_{\mathbb{R}^3}\tr(\mathfrak{b}^-\mathfrak{a}^-)\,\d^3\mathbf{y}
\ee
is itself non-zero. Perturbatively, this means that the version of sdYM theory that leads to APS boundary conditions theory has infinitely many non-trivial tree-level amplitudes. While there is nothing wrong with this in principle, it again means that these boundary conditions will not lead to a simple expansion around the self-dual sector: in this theory, we cannot expect the MHV tree amplitude to be any simpler than it is for full Yang-Mills in AdS!


\subsection{An appropriate polarisation}\label{subsec:polar_proof}

Inspired by these failures, we can precisely state what sort of polarisation we are looking for. That is, we are looking for a polarisation $P^{\pm}$ of solutions $A$ to the sdYM equations such that any regular solution is uniquely parametrised by its source $P^+[A|_{z=0}]$, but its response $P^-[A|_{z=0}]$ vanishes. This will ensure that if we perform a Legendre transform proportional to $P^-[A|_{z=0}]$, the on-shell action still vanishes.

Let $\mathcal B(\R^3)$ be the space of Lie-algebra-valued one-forms on $\R^3$ which decay at infinity. The pair of coordinates for $A$ we seek is determined by
\begin{equation}
    P^{\pm} : \mathcal B(\R^3) \to C^{\infty}(\R^3_{\mathbf q} \setminus \{0\}, \mathfrak g )\,,
\end{equation}
so that for any well-behaved 1-form $a\in\mathcal{B}(\R^3)$, $P^{\pm}[a]$ is a Lie-algebra-valued scalar on the Fourier space $\R^{3}_{\mathbf{q}}$, with the Fourier modes labelled by $\mathbf{q}$. We require that $P^{\pm}$ admits a formal power-series expansion
\begin{equation}\label{homog-expand}
    P^{\pm}[a] = \sum_{n=1}^{\infty} P_{(n)}^{\pm}[a]\,,
\end{equation}
where $P_{(n)}^{\pm}$ is homogeneous of degree $n$ in its argument, $a$. Furthermore, we require that $P^{\pm}$ are translationally covariant, meaning that
\be\label{trans-cov}
P^{\pm}[a(\mathbf y - \mathbf y')](\mathbf q) = e^{-\im\,\mathbf q \cdot \mathbf y'}\, P^{\pm}[a(\mathbf y)](\mathbf q)\,,
\ee
under a change of origin by $\mathbf{y}'$ in $\R^3$.

For any bulk solution $A$ of the sdYM equations, let $a(z) =A|_{\Sigma_z}$ denote its pullback to the radial slice $\Sigma_z$. We want the boundary modes $P^{\pm}[a(0)]$ to parametrise the regular/non-regular parts of $A$ modulo gauge; this leads to three basic conditions on $P^{\pm}$: 
\begin{enumerate}
    \item Under a boundary gauge transformation $h$ satisfying $h(\mathbf y) \to 1$ as $|\mathbf y| \to \infty$, $a$ transforms as $a^{h} = h^{-1} a h + h^{-1} \d_3 h$, where $\d_3$ is the exterior derivative on the boundary. For all such $h$, we require that $P^{\pm}[a^h] = P^{\pm}[a]$.
    \item We demand the linear part of $P^{\pm}$ matches the decomposition into regular/non-regular solutions to the linearised sdYM equations given by \eqref{eq:linear}. This corresponds to the requirement
    \begin{equation}
        P_{(1)}^{\pm}[a](\mathbf q) = \kappa^{\pm}_{\al}\, \kappa^{\pm}_{\beta}\, a^{\al\beta}(\mathbf q)\,,
    \end{equation}
    which also fixes a normalisation for the linearised modes.
    \item When the bulk $A$ solves the sdYM equations $F^-(A) = 0$, the coordinates evolve slice-by-slice as
    \begin{equation}
        P^{\pm}[a(z)](\mathbf q) = e^{\mp k\, z}\, P^{\pm}[a(0)](\mathbf q)\,.
    \end{equation}
\end{enumerate}

Effectively, the role of the coordinates $P^{\pm}[a]$ is to linearise the evolution of the non-linear sdYM equations. 
We will now show that under these three conditions, modulo gauge, we have a $z$-independent perturbative bijection between
\begin{equation}\label{bijection}
    a(z)\leftrightarrow (P^-[a(z)], P^+[a(z)])
\end{equation}
for all $A$ that solve the sdYM equations in the bulk. Furthermore, we will show that $A$ is regular if and only if $P^-[a(0)] = 0$, so that any regular solution of the sdYM equations can be sourced by specifying $P^+[a(0)](\mathbf{q})$.

\medskip

To prove the first statement we only need conditions (1.) and (2.). Without loss of generality, take $z=0$. Introducing the rescaled coordinates $a^{\pm}(\mathbf q) \equiv \mp\frac{1}{\sqrt{2}\,k}\,P^{\pm}[a](\mathbf q)$ for future convenience, we need to invert
\begin{equation}
    P^{\pm}[a](\mathbf q) = \mp\sqrt{2}\,k\,a^{\pm}(\mathbf q)\,.
\end{equation}
So we are looking for a boundary one-form $a[a^{+}, a^-]$, modulo gauge. Picking an explicit gauge, we expand
\begin{equation}
    a[a^{+}, a^-] = \sum_{n=1}^{\infty} a_{(n)}\,,
\end{equation}
where $a_{(n)}$ is homogeneous of degree $n$ in its inputs. This can be matched against the expansion \eqref{homog-expand} of $P^{\pm}[a]$ to obtain a sequence of constraints:
\begin{equation}
\begin{aligned}
    P_{(1)}^{\pm}[a_{(1)}] = \mp\sqrt{2}\,k\,a^{\pm} &\implies a_{(1)} = L(-\sqrt{2}\,k\,a^+, \sqrt{2}\,k\,a^-)\,, \\
    P_{(1)}^{\pm}[a_{(2)}] + P_{(2)}^{\pm}[a_{(1)}] = 0 &\implies a_{(2)} = -L(P_{(2)}^{+}[a_{(1)}],P_{(2)}^{-}[a_{(1)}])\,,\\
    &\;\;\vdots
\end{aligned}
\end{equation}
where $L$ is uniquely determined by the choice of gauge, since at linear order $P^{\pm}_{(1)}$ picks out two linearly gauge-invariant components of $a$. 

Now, proceeding order-by-order, we can construct $a_{(n)}$ perturbatively from lower orders in the expansion of $a$. We therefore obtain
\begin{multline}\label{eq:inv-ax}
    a_{\al\beta}(z, \mathbf q)=(2\pi)^3\sum_{n=1}^{\infty} \,\sum_{\sigma_i \in \{\pm\}} \int \prod_{i=1}^n\frac{\d^3 \mathbf q_i}{(2\pi)^3}\,\delta^{3}\!\left(\sum_{i=1}^n \mathbf q_i - \mathbf q \right) \\
    \times\,\mathcal L_{\al\beta}(\mathbf q_1, \dots, \mathbf q_n)^{\sigma_1\cdots\sigma_n} \, a^{\sigma_1}(z,\mathbf q_1)\cdots a^{\sigma_n}(z,\mathbf q_n)\,,
\end{multline}
for some gauge-dependent, $z$-independent kernel $\mathcal L_{\al\beta}(\mathbf q_1, \dots, \mathbf q_n)^{\sigma_1\cdots\sigma_n}$. Conditions (1.) and (2.) therefore provide an explicit inverse, establishing that for every $z$, there is a perturbative bijection $a(z)\leftrightarrow (P^-[a(z)], P^+[a(z)])$.

Now let us assume condition (3.). Clearly, since $a^{\pm}(z,\mathbf q) = e^{\mp k\,z}a^{\pm}(0,\mathbf q)$, it immediately follows from~\eqref{eq:inv-ax} that $P^-[a(0)] = 0$ implies that $A$ is regular in the bulk. Conversely, suppose that $P^-[a(0)] \neq 0$; if $A$ were regular in some gauge, then the gauge-invariant functional $P^-[a(z)](\mathbf q)$ would remain bounded as $z \to \infty$, contradicting $P^-[a(z)](\mathbf q) = e^{+kz} P^-[a(0)](\mathbf q)$, so $A$ will not be regular. This completes the proof that $(P^{-}[a(z)],P^{+}[a(z)])$ perturbatively contains the same information as $a(z)$, and the bulk field $A$ is a regular solution of the sdYM equations if and only if $P^{-}[a(0)]$ vanishes.

\medskip

At this point, we have identified the appropriate conditions to impose on the coordinates $P^{\pm}[a]$ and established how the bulk field $A$ is reconstructed from them. Before constructing these coordinates explicitly, we first establish that the choice of $P^{\pm}$ (if they exist) is unique given the conditions (1. -- 3.). Suppose $\tilde P^{\pm}[a]$ is some different choice of coordinates satisfying conditions (1. -- 3.). Condition (2.) implies that $P^{\pm}_{(1)} = \tilde P_{(1)}^{\pm}$; using the $z$-independent bijection \eqref{bijection}, it follows that
\begin{equation}\label{eq:corr-tilde}
    \tilde P^{\pm} [a(z)] =  P^{\pm}[a(z)] + \sum_{n \geq 2} G_{(n)}^{\pm}[P^{+}[a(z)], P^{-}[a(z)]]\,,
\end{equation}
for some $G_{(n)}^{\pm}$ which are homogeneous of degree $n$.

Now, using condition (3.), the non-linear arguments in $G_{(n)}^{\pm}$ will evolve in $z$ according to independent momenta $\mathbf q_i$ subject (by~\eqref{trans-cov}) to $\sum_i \mathbf q_i = \mathbf q$. Schematically, this means that
\begin{equation}
    \tilde P^{\pm} [a(0)] =  P^{\pm}[a(0)] + e^{\pm k\, z}\, \sum_{n \geq 2} G_{(n)}^{\pm} [e^{-\sigma_i\, k_i z}\,P^{\sigma_i}[a(0)]]\,.
\end{equation}
Comparing with~\eqref{eq:corr-tilde} at $z=0$, the $z$-dependence only cancels when $\pm k = \sum_i \sigma_i k_i$, which is never true for generic 3-momenta $\{\mathbf{q}_i\}$. Therefore, $G_{(n)}^{\pm}$ must be identically zero for each $n\geq2$, giving $P^{\pm} = \tilde P^{\pm}$ to all orders.

This establishes that any gauge-invariant polarisation satisfying the conditions (1. -- 3.) is unique, so there is at \emph{most} one valid polarisation compatible with sdYM on $\R^4_+$; our goal is now to construct it explicitly.


\subsection{Constructing the polarisation}

Having characterised $P^{\pm}$ by the conditions (1. -- 3.), we now turn to their explicit construction. Note that at no point in our arguments did we need to explicitly use the sdYM equations at the non-linear level; this indicates that the existence of $P^{\pm}$ is a feature of the sdYM equations in $\R^4_+$.

In the complexification of $\R^4_+$, let 
\begin{equation}\label{alpha-plane}
    H_{x,\lam} = \{x^{\al\dal} + \lam^{\al} \xi^{\dal}\,|\, \xi \in \mathbb C^2\}
\end{equation}
be the 2-plane containing the point $x^{\alpha\dot\alpha}$ which is totally null and asd: that is, every tangent vector $v^{\alpha\dot\alpha}$ to $H_{x,\lambda}$ is null and proportional to a fixed undotted spinor $\lambda^{\alpha}$, $v^{\alpha\dot\alpha}=\lambda^{\alpha}\xi^{\dot\alpha}$ for arbitrary $\xi^{\dot\alpha}$. Such totally null asd 2-planes are sometimes called $\alpha$-planes in the twistor theory literature.

Now, any gauge field $A$ which obeys the sdYM equations $F^-(A)=0$ is flat upon restriction to any $H_{x,\lambda}$: $F|_{H_{x,\lambda}}=0$. Therefore, any closed Wilson loop on $H_{x,\lambda}$ constructed from the sd connection $A|_{H_{x,\lambda}}$ will give the identity. We will see that the desired polarisation $P^{\pm}$ can be obtained by constructing an appropriate Wilson loop of this sort.

\begin{figure}[t]
\centering
     \includegraphics[width=0.6\textwidth]{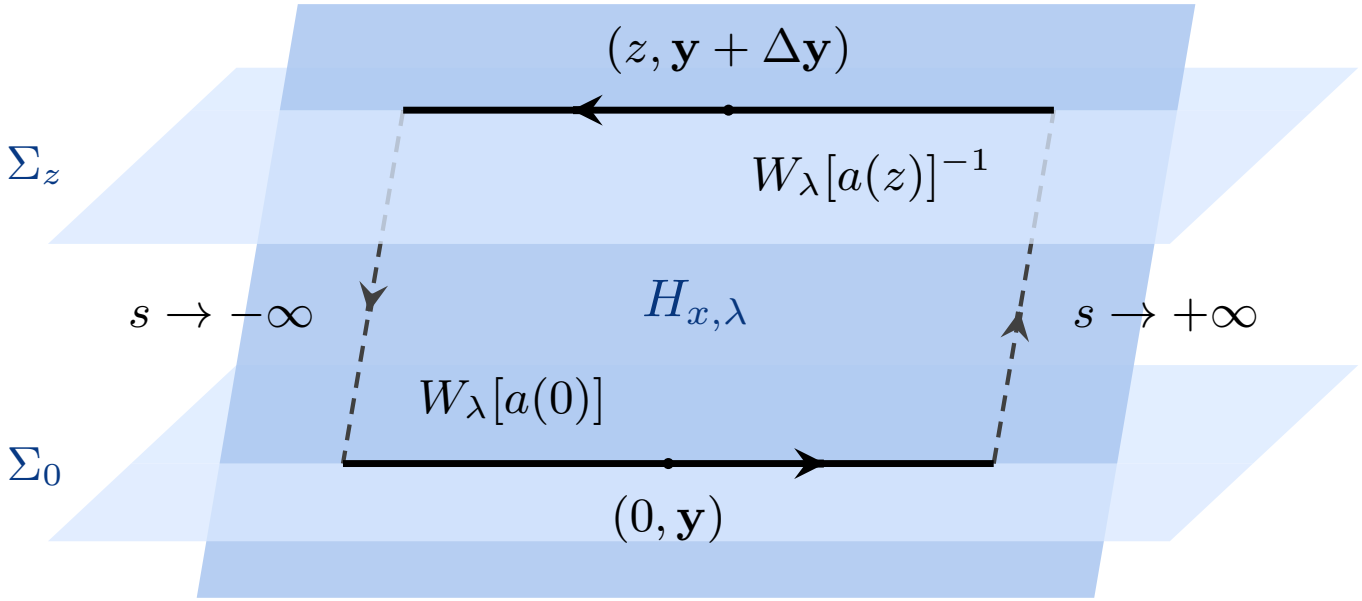}
    \caption{\emph{Wilson loop on the $\alpha$-plane $H_{x,\lambda}$.
    The two solid lines run along $v_{\alpha\beta}=\lambda_\alpha\lambda_\beta$
    on the radial slices $\Sigma_0$ and $\Sigma_z$. The closed contour traverses the upper line in reverse. The Wilson lines of the dashed segments are the identity by falloff of the gauge field at spatial infinity, so flatness gives
    $W_{\lambda}(\mathbf y+\Delta\mathbf y)[a(z)]=W_{\lambda}(\mathbf y)[a(0)]$.}}
    \label{fig:alpha-plane-wilson-loop}
\end{figure}
The Wilson loop of interest consists of four pieces, shown in Figure~\ref{fig:alpha-plane-wilson-loop}. The first goes through the point $(0, \mathbf y)$ and runs along the boundary in the direction $(\mathbf v_{\lam})_{\al\beta} = \lam_{\al} \lam_\beta$, so its Wilson line contribution is
\begin{equation}
    W_{\lam}(\mathbf y)[a(0)] = \mathcal P\,\exp\!\left( \int_{-\infty}^{\infty} \d s \, \lam^{\al} \lam^{\beta} \, a_{\al\beta}(0, \mathbf y + s\mathbf v_{\lam}) \right)\,,
\end{equation}
where $\mathcal{P}$ denotes path-ordering. Observe that $W_{\lam}(\mathbf y)[a(0)]$ only depends on the pullback of $A$ to the surface $\Sigma_0$.

The second piece runs at some fixed height $z > 0$, and goes through the point $(z, \mathbf y + \Delta \mathbf y)$, where
\begin{equation}
    \Delta y^{\al\beta} = \sqrt 2\, z\, \frac{\lam^{(\al}\,\hat \lam^{\beta)}}{\la \lam \hat \lam \ra}\,,
\end{equation}
with $\hat \lam$ the Euclidean conjugate of $\lam$: $\hat{\lambda}_{\alpha}=(-\bar{\lambda}_1,\bar{\lambda}_0)$. The purely imaginary shift $\Delta \mathbf y$ ensures that $(0,\mathbf y)$ and $(z, \mathbf y + \Delta \mathbf y)$ lie on the same $\al$-plane. The Wilson line now runs along $\Sigma_z$, passing through $(z,\mathbf{y}+\Delta\mathbf{y})$ in the opposite direction along $\mathbf v_{\lambda}$, contributing $W_{\lam}(\mathbf y + \Delta \mathbf y)[a(z)]^{-1}$, where
\begin{equation}
    W_{\lam}(\mathbf y+\Delta \mathbf y)[a(z)] = \mathcal P\,\exp\!\left(\int_{-\infty}^{\infty} \d s \, \lam^{\al} \lam^{\beta} \, a_{\al\beta}(z, \mathbf y+\Delta \mathbf y + s\mathbf v_{\lam}) \right).
\end{equation}
The two connecting segments both lie at spatial infinity on each radial slice, so for any $a$ which decays sufficiently quickly, the contribution of these two pieces is the identity. 

By the triviality of the full Wilson loop (since the bulk gauge connection is sd and the loop lies entirely in $H_{x,\lambda}$), it follows that 
\begin{equation}\label{WLtriv1}
    W_{\lam}(\mathbf y+\Delta \mathbf y)[a(z)] =  W_{\lam}(\mathbf y)[a(0)]\,.
\end{equation}
Now take the transverse Fourier transform:
\begin{equation}\label{Poldef1}
    P^{\pm}[a(z)](\mathbf q) = \int \d^2 \mathbf y_{\perp}\, e^{-\im\, \mathbf q \cdot \mathbf y_{\perp}}\left( W_{\kappa^{\pm}(\mathbf q)}(\mathbf y_{\perp})[a(z)] - 1\right)\,,
\end{equation}
where the $\mathbf{y}_{\perp}$ integral is over the 2-plane transverse to the Wilson line along $\mathbf{v}_{\kappa^{\pm}}$ in $\Sigma_z$. Note that in this integral, for each fixed $\mathbf{q}$, the Wilson line is defined by $\lambda=\kappa^{\pm}(\mathbf{q})$.

Under Fourier transform, the imaginary shift $\Delta \mathbf y$ becomes $e^{\mp k\,z}$, so combined with \eqref{WLtriv1} this implies that 
\begin{equation}
     P^{\pm}[a(z)](\mathbf q) = e^{\mp k\,z}\, P^{\pm}[a(0)](\mathbf q)\,,
\end{equation}
as required by condition (3.). Furthermore, since $P^{\pm}$ is constructed from manifestly gauge-invariant Wilson lines it is also gauge-invariant, satisfying condition (1.). Finally, perturbatively expanding the Wilson line in \eqref{Poldef1} gives the explicit perturbative expression
\begin{equation}\label{multi-pol}
     P^{{\pm}}[a(z)](\mathbf q) = \sum_{n=1}^{\infty} \int \left(\prod_{i=1}^n \frac{\d^3 \mathbf q_i}{(2\pi)^3}\right) (2\pi)^3\, \delta^{3}\!\left(\sum_{i=1}^n \mathbf q_i - \mathbf q\right) \frac{\prod_{i=1}^n \big(\kappa^{{\pm}} \kappa^{{\pm}} \cdot a(z, \mathbf q_i)\big)}{\prod_{r=1}^{n-1} \big(\im\,\kappa^{{\pm}} \kappa^{{\pm}} \cdot (\mathbf q_1 + \cdots + \mathbf q_r)\big)}\,,
\end{equation}
demonstrating that condition (2.) is satisfied. We have therefore found the unique $P^{\pm}$ satisfying the desired conditions for coordinates on $A$.


\subsection{The emergence of boundary vertices}\label{sec:bdry_vertices}

Having found the unique gauge-invariant coordinates $P^{\pm}[a(z)](\mathbf q)$, their canonical conjugates $\d_a^\dagger b = 0$ are fixed by the boundary symplectic potential. On restriction to the boundary Gauss constraint $(\partial+a)\cdot b=0$, we have a symplectic potential on $\Sigma_z$
\begin{multline}\label{eq:pot}
    \Theta(z) = \sqrt{2}\int_{\Sigma_z} \d^3 \mathbf y \,\tr(b(z) \cdot \delta a(z)) \\
    = \sqrt{2}\int \frac{\d^3 \mathbf q}{(2\pi)^3} \tr\!\left(b^+(z,-\mathbf q)\,\delta P^+[a(z)](\mathbf q) + b^-(z,-\mathbf q)\,\delta P^-[a(z)](\mathbf q)\right),
\end{multline}
where $b^{\pm}(z) = b^{\pm}[a(z), b(z)]$ on every radial slice. Restricted to the bulk equations of motion, the symplectic potential $\Theta(z)$ is independent of $z$. This implies that
\begin{equation}
    b^{\pm}(z,\mathbf q) = e^{\pm k\,z}\, b^{\pm}(0,\mathbf q)\,,
\end{equation}
so that (by similar arguments to those we invoked for the gauge field) $b^-$ parametrises the degrees of freedom for regular bulk solutions of the non-linear equations of motion. Similarly, $b^+$ parametrises the purely non-regular bulk solutions. 

Let us define
\be\label{a_pm-def}
a^{\pm}(z,\mathbf{q}):=\mp\frac{1}{\sqrt{2}\,k}\, P^{\pm}[a(z)](\mathbf q)\,.
\ee
This enables us to replace the naive boundary Legendre transform \eqref{SDact+bdry} with the gauge-invariant, non-linear Legendre transform
\begin{equation}\label{eq:good_polar}
S[A,B] \to S[A,B]-\int\limits_{z=0}\frac{\d^{3}\mathbf{q}}{(2\pi)^3}\,2\,k\,\tr\!\left(b^{-}(-\mathbf q)\, a^{-}(\mathbf q)\right)\,,
\end{equation}
which clearly vanishes on regular solutions to the bulk equations of motion. This new action allows us to specify the non-linear initial data $(a^+, b^-)$, and all choices of such data extend to regular solutions to the bulk equations of motion.

\medskip

Now, it is possible to find an alternative interpretation of this non-linear boundary term in terms of more familiar linear excitations of the boundary fields. To do so, fix lightcone gauge with lightcone vector $\mathbf m_{\al\beta} = o_{\al} o_{\beta}$, so that $\mathbf m\cdot a(z) = 0$ for all radial slices $\Sigma_z$. Because the light-cone reconstruction of $a$ from $a^\pm$ contains terms of arbitrarily high degree, its coupling to $b$ gives boundary vertices with one $b$-leg and $n$ $a$-legs for each $n\geq2$.

To extract the boundary vertices, introduce the fixed external boundary source $b^{\text{in}}$ for $b^-$ and promote $a^-$ to an independent boundary variable. Splitting the boundary inversion $a[a^+,a^-]$ into its linear and non-linear parts in lightcone gauge,
\begin{equation}\label{eq:a_exp}
    a[a^{+}, a^-] = a_{(1)}[a^{+}, a^{-}] + \sum_{n\geq2}a_{(n)}[a^+, a^-]\,,
\end{equation}
where $a_{(n)}$ is homogeneous of degree $n$ in $(a^+, a^-)$, we can rewrite the Legendre transform of~\eqref{eq:good_polar} as
\begin{multline}\label{eq:bd_split}
    S_{\text{bd}} = -\sqrt{2}\int \d^3 \mathbf y\,\tr\!\left(b\cdot\big(a - a_{(1)}[a^+, a^-]\big)\right)
      - \int \frac{\d^3 \mathbf q}{(2\pi)^3}\,2\,k\,\tr\!\left(b^{\text{in}}(-\mathbf q)\, a^-(\mathbf q)\right)
  \\+ \sqrt{2}\int \d^3 \mathbf y\,\tr\!\left(b\cdot\sum_{n\geq2} a_{(n)}[a^+, a^-]\right),
\end{multline}
where $(a^+, b^{\text{in}})$ are held fixed while $a$, $b$ and $a^-$ are varied freely. Indeed, varying $a$ cancels the boundary variation of $S[A,B]$, varying $b$ enforces the constraint $a = a[a^+, a^-]$ and varying $a^-$ sets $b^- = b^{\text{in}}$, which on-shell reduces~\eqref{eq:bd_split} back to~\eqref{eq:good_polar}.

One now sees that the first two terms in~\eqref{eq:bd_split} combine into the naive linearised Legendre transform of \eqref{SDact+bdry} restricted to lightcone gauge with boundary data $(a^+, b^{\text{in}})$ -- the corresponding momentum eigenstates will be defined shortly in Section~\ref{sec:FeynmanRules}. Treating the third term of~\eqref{eq:bd_split} as a boundary interaction, the variational problem for fixing regular \emph{linearised} boundary perturbations in lightcone gauge in the presence of these vertices is equivalent to fixing the fully \emph{non-linear} initial data $(a^+, b^-)$ on the boundary.

To explicitly evaluate these boundary vertices, we need to run the inversion procedure of Section~\ref{subsec:polar_proof} to get $a_{(n)}[a^+, a^-]$ for $n\geq 2$ in lightcone gauge. This procedure gives
\begin{multline}
    \sum_{n=2}^{\infty} a^{\al\beta}_{(n)}(\mathbf q)
    = -\sqrt{2}\,(2\pi)^3 \sum_{n=2}^{\infty} \sum_{\sigma_i \in \{\pm\}}
      \int \left(\prod_{i=1}^n \frac{\d^3 \mathbf q_i}{(2\pi)^3}\right)
      \delta^{3}\!\left(\sum_{i=1}^n \mathbf q_i - \mathbf q\right) \\
      \times \frac{o^{(\al}\sum_{r=1}^n k_r \la o\, \kappa_r^{\sigma_r} \ra\, \kappa_{r}^{-\sigma_r\,\beta)}}{\la o\, \kappa_1^{\sigma_1} \ra \la \kappa_1^{\sigma_1} \kappa_2^{\sigma_2} \ra \cdots \la \kappa_n^{\sigma_n} o \ra}\,
      a^{\sigma_1}(\mathbf q_1)\cdots a^{\sigma_n}(\mathbf q_n)\,,
\end{multline}
producing an infinite tower of effective boundary vertices which must be incorporated into the calculation of any AdS amplitudes.


\section{Feynman rules and boundary vertices}\label{sec:FeynmanRules}

The scattering of external sources corresponding to regular bulk solutions of the sdYM equations is equivalent to scattering linearised perturbations of $\mathfrak a^+$, $\mathfrak b^-$ upon picking a gauge for the bulk and boundary gauge fields and introducing an effective boundary vertex. The role of this effective boundary vertex is to implement the non-linear redefinition of the sources in terms of linearised perturbations of the fields. In lightcone gauge set by $\mathbf m^{\alpha\beta}=o^{\alpha}\,o^{\beta}$, the boundary degrees of freedom corresponding to regular solutions of the linear bulk equations of motion are 
\begin{equation}\label{norm-bvs}
\begin{aligned}
   \mathfrak{a}^+_{\al\beta}(\mathbf{y}) &= \sqrt 2\, k\, \frac{o_{(\al}\, \kappa_{\beta)}^-}{\la o\, \kappa^+ \ra}\, e^{\im\, \mathbf{q} \cdot \mathbf{y}}\,, \\
    \mathfrak{b}^-_{\al\beta}(\mathbf{y}) &= \kappa^+_{\al}\, \kappa^+_{\beta}\, e^{\im\, \mathbf{q} \cdot \mathbf{y}}\,,
\end{aligned}
\end{equation}
where $\mathbf{q}$ is the spatial momentum associated with the incoming state.

In addition to the bulk interaction vertices defined by the action, we must account for the correct non-linear polarisation of the boundary degrees of freedom, which can be operationalised with effective boundary vertices. In this gauge, the effective boundary vertices required to impose triviality of the self-dual sector are given by (for $n \geq 3$)
\begin{equation}\label{bd-vertex}
    V_{\text{bd}}(b_1^{\sigma_1}, a_2^{\sigma_2}, a_3^{\sigma_3}, \cdots, a_n^{\sigma_n}) = -\sqrt2\, \frac{\la 1^{ \sigma_1}\, o \ra}{\la o\, 2^{\sigma_2} \ra \cdots \la n^{\sigma_n} o \ra} \, \sum_{r=2}^n k_r\, \la o\, r^{\sigma_r} \ra \,\la 1^{\sigma_1}\, r^{-\sigma_r} \ra\,.
\end{equation}
Here $|i^{\pm}\ra\equiv|\kappa_i^{\pm}\ra$, and the labels $\sigma_i=\pm1$ indicate whether the $i^{\mathrm{th}}$ leg of this boundary vertex is an external state of the AdS amplitude ($\sigma_i=+1$) or is connected to a bulk-to-boundary propagator ($\sigma_i=-1$). 

Note that if the $b$-leg of the boundary vertex connects to the bulk, it will do so via a $B$-to-$A$ propagator, so it will propagate into the bulk as an $A$ field. Conversely, any of the $a$-legs of the boundary vertex connected to the bulk will propagate into the bulk as a $B$ field. Crucially, this means that even in the presence of these boundary vertices, the total MHV degree of a diagram -- or equivalently, the number of external $b$ states -- remains entirely determined by the number of insertions of the bulk $\tr(B\wedge B)$ vertex. 


In practical terms, the Witten diagrams contributing to any AdS scattering amplitude are constructed using the bulk-to-bulk propagator in our chosen lightcone gauge:
\begin{multline}\label{BtoB}
G^{BA}_{i\mu}(\mathbf{q};z,w)=\Theta(w-z)\,e^{-k(w-z)}\,\Pi^{+}_{ij}\left(\delta_{j\mu}-\frac{\mathbf{m}_j\,p^{-}_{\mu}(\mathbf{q})}{\mathbf{m}\cdot\mathbf{q}}\right) \\
-\Theta(z-w)\,e^{-k(z-w)}\,\Pi^-_{ij}\left(\delta_{j\mu}-\frac{\mathbf{m}_j\,p^{+}_{\mu}(\mathbf{q})}{\mathbf{m}\cdot\mathbf{q}}\right)-\im\,\frac{\mathbf{m}_i\,n_\mu}{\mathbf{m}\cdot\mathbf{q}}\,\delta(z-w)\,,
\end{multline}
where $\Theta(z)$ is the Heaviside step function. The bulk-to-boundary propagator for $B$ is obtained by taking $w\to0$ and projecting the 4-vector index onto its value tangential to the boundary: 
\be\label{atoB}
K^{B}_{ij}(\mathbf{q};z)=-e^{-k\,z}\,\Pi^{-}_{ik}\left(\delta_{kj}-\frac{\mathbf{m}_k\,\mathbf{q}_{j}}{\mathbf{m}\cdot\mathbf{q}}\right)\,,
\ee
with the bulk index $i$ identified with $B_{\alpha\beta}$ in the obvious way and the boundary index $j$ contracted into a boundary $b$ source (or an $a$-leg of a boundary vertex). Similarly, one finds that
\be\label{btoA}
K^{A}_{\mu j}(\mathbf{q};z)=e^{-k\,z}\,\Pi^{+}_{kj}\left(\delta_{k\mu}-\frac{\mathbf m_k\,p^{+}_{\mu}(\mathbf{q})}{\mathbf{m}\cdot\mathbf{q}}\right)\,.
\ee
It is straightforward to show that the on-shell bulk fields corresponding to the boundary values \eqref{norm-bvs} are
\be\label{wave-fncs}
A_{\alpha\dot\alpha}(z,\mathbf{y})=\im\,\frac{o_{\alpha}\,\tilde{\kappa}^+_{\dot\alpha}}{\la o\,\kappa^+\ra}\,e^{-k\,z}\,e^{\im\,\mathbf{q}\cdot\mathbf{y}}\,, \qquad B_{\alpha\beta}(z,\mathbf{y})=\kappa^{+}_{\alpha}\,\kappa^+_{\beta}\,e^{-k\,z}\,e^{\im\,\mathbf{q}\cdot\mathbf{y}}\,,
\ee
as expected.

The full colour-ordered, $n$-point boundary correlator then includes contributions from all possible ways in which the external states can propagate into the bulk, after potentially calling upon a boundary vertex. Every time such a vertex is called upon, the resulting outputs can be seen as multi-particle asymptotic states.



\section{MHV diagrams in AdS}
\label{sec:Sewing}

Armed with the Feynman rules of the Chalmers-Siegel action appropriate for a perturbative expansion around the self-dual sector (\emph{ie}, including the contributions from effective boundary vertices \eqref{bd-vertex} discussed above), one can proceed to compute AdS amplitudes through the explicit calculation of Feynman-Witten diagrams. 

The structure of the resulting amplitudes is remarkably simple when they are graded by helicity, and it turns out their computation is facilitated by a simple set of rules, constituting the MHV diagram formalism in AdS. In this section, we present these MHV rules, which result in explicit formulae for N$^k$MHV AdS tree amplitudes similar to standard MHV diagrams in flat space. While the derivation of these rules is clear using the formulation of the theory in twistor space, we defer this detailed proof to forthcoming work~\cite{Adamo:2027toappear} and simply state the rules here. It is straightforward (if somewhat tedious) to confirm their validity at low numbers of points by direct calculation using the Feynman rules of the chiral action (including the effective boundary vertices) provided in the previous section, using diagrams with any number of positive helicity boundary insertions $\mathfrak{a}^+=\Pi^+[a]$ and $k+2$ negative helicity boundary insertions $\mathfrak{b}^-=\Pi^-[b]$. We have verified them analytically in twistor space, and numerically through direct space-time calculations up to 16 points and N$^8$MHV.




\medskip

Having chosen our boundary conditions to trivialise the self-dual sector, AdS amplitudes with either all or all but one external helicities positive both vanish: 
\begin{equation}\label{all-+}
    \mathcal{A}_{n}^{\text{N$^{-2}$MHV}} = \mathcal{A}^{\text{N$^{-1}$MHV}}_n = 0\,.
\end{equation}
The colour-ordered MHV amplitude, with two negative helicity gluons labelled as $r,s$, is given by the familiar Parke-Taylor formula, but now with 3-momentum conservation and a simple energy pole:
\begin{equation}
\label{MHV-tree2}
    \mathcal A^{\text{MHV}}_n = \frac{1}{E}\,\delta^3\!\left(\sum_{i=1}^{n} \mathbf{q}_i\right) \frac{\la r^+s^+\ra^4}{\la 1^+2^+ \ra \cdots \la n^+1^+ \ra}\,,
\end{equation}
where $E = \sum_i |\mathbf{q}_i|$ is the sum of the magnitudes of the external momenta and for each particle we use the spinors $|i^+\ra= |\kappa^+_i\ra$ built from the 3-momentum $\mathbf{q}_i$ as in~\eqref{kappadef}. 

Just as for the MHV formalism in flat space~\cite{Cachazo:2004kj}, going beyond the MHV sector requires an off-shell continuation of these amplitudes so that they can be treated as vertices. The off-shell MHV vertices $\mathcal{V}$ are simply the Parke-Taylor factor in \eqref{MHV-tree2} -- that is, the MHV amplitude \eqref{MHV-tree2}, stripped of both its 3-momentum conserving $\delta$-function and overall factor of $1/E$, but including the $\la rs\ra^4$ numerator. It remains to give an off-shell prescription for each spinor corresponding to a propagator attached to the MHV vertex. In flat space, this is the CSW prescription~\cite{Cachazo:2004kj} which entails choosing a reference spinor, but in AdS there is a canonical choice. Suppose an internal propagator carries spatial momentum $\mathbf{k}$. As usual, this can be completed to a null 4-momentum as either $p^\pm(\mathbf{k})$, with associated spinors $|\kappa^\pm(\mathbf{k})\ra$. 

Whether $|\kappa^+(\mathbf{k})\ra$ or $|\kappa^-(\mathbf{k})\ra$ is used in the corresponding MHV vertex depends on where this vertex lies in a given MHV diagram. It is determined by the following rules:
\begin{itemize}
    \item[-] Let $\Gamma$ be a tree graph, with $V_\Gamma$ its set of MHV vertices and $\mathcal{E}_\Gamma$ its set of internal edges/propagators. Internal edges can only connect $B$ legs to $A$ legs among these vertices. For a tree diagram contributing to the N$^k$MHV amplitude we have $|V_\Gamma|=k+1$ and $|\mathcal{E}_\Gamma|=k$.
    \item[-] Draw this graph in $\R^4_+$ and label each vertex $v\in V_\Gamma$ by its radial coordinate $z_v>0$. Without loss of generality, assume $z_u\neq z_v$ if $u\neq v$ so that all `heights' are distinct.
    \item[-] Pick an (arbitrary) vertex in the tree and declare it to be the root. Label each edge $e\in \mathcal{E}_\Gamma$ by its 3-momentum $\mathbf{k}_e$ with the convention that this momentum flows \emph{towards} the root. 
    \item[-] Suppose two vertices $u,v$ are joined by a propagator carrying momentum $\mathbf{k}_{e}$, and suppose $u$ is closer (\emph{ie}, separated by fewer edges) to the chosen root than $v$. Use $|\kappa^+(\mathbf{k}_e)\ra$ in both MHV vertices $\mathcal{V}_u$, $\mathcal{V}_v$ attached to this edge when $z_u>z_v$ and $|\kappa^-(\mathbf{k}_e)\ra$ in both MHV vertices when $z_u<z_v$.
\end{itemize} 

Using $p^\pm(\mathbf{k})=-p^\mp(-\mathbf{k})$ and the fact that the product of any two MHV vertices joined by a propagator according to this prescription has homogeneity zero in $|\kappa^\pm(\mathbf{k}_e)\ra$ (since edges always connect a $B$ to an $A$), it can be checked that this prescription is independent of the choice of root. However, it is important that the prescription \emph{does} depend on the relative `height', or radial ordering, of the vertices in $\R^4_+$. With a given radial ordering, the contribution of $\Gamma$ to the N$^k$MHV amplitude involves the product 
\[
\prod_{e\in \mathcal{E}_\Gamma} \frac{1}{2K_e} \prod_{v\in V_\Gamma} \mathcal{V}_v
\]
of the magnitudes $K_e = |\mathbf{k}_e|$ of the 3-momentum in each propagator and all its MHV vertices, constructed according to this prescription. 

This is not yet the full prescription for the contribution of $\Gamma$ to the AdS N$^k$MHV amplitude, though. As for any theory in the Poincar{\'e} patch of AdS (or the inflationary patch of dS), there are further factors arising from integration over the radial locations of the vertices which produce poles in `partial energies'. These additional factors are not special to MHV diagrams and are determined by the same universal cutting rules found in~\cite{Melville:2021lst,Goodhew:2021oqg}. We repeat them here for convenience:
\begin{itemize}
    \item[-] For each vertex $v\in V_\Gamma$, let $I_v$ be the set of external edges attached directly to $v$ and $E_v = \sum_{i\in I_v} |\mathbf{q}_i|$ be the sum of energies of the corresponding external particles.
    \item[-] Suppose $\Gamma$ has vertices whose radial locations obey 
    \[
     z_{\sigma(k+1)} > \cdots >z_{\sigma(1)} > 0\,,
    \]
    where $\sigma\in S_{k+1}$ is some permutation of $V_\Gamma$. The integral over the difference 
    \[
    z_{\sigma(m)}-z_{\sigma(m-1)}
    \]
    between the radial location of vertices $\sigma(m)$, $\sigma(m-1)$ that are adjacent in height (but do not necessarily share an edge) gives a denominator
    \[
    D_{\sigma,m} = \sum_{a=m}^{k+1} E_{\sigma(a)} \ + \sum_{\substack{b<m\le c\\
      (\sigma(b),\sigma(c))\in \mathcal{E}_\Gamma}} K_{\sigma(b),\sigma(c)}\,.
    \] 
\end{itemize}

In other words, the radial integrals give a factor of 
$\prod_{m=1}^{k+1} \frac{1}{D_{\sigma,m}}$, 
where we think of the $m^{\text{th}}$ vertex as contributing a denominator which is the sum of external energies flowing either directly into it or into any \emph{higher} vertex, plus the energies of internal propagators which bridge the gap between it and the next vertex lower in the ordering. For example, the highest vertex in $\Gamma$ contributes a factor involving the sum of energies of all states and all propagators attached directly to this vertex, whilst the factor associated to the lowest vertex is just the total external energy $E=\sum_{i=1}^n |\mathbf{q}_i|$.

Finally, the N$^k$MHV tree amplitude is obtained by summing these factors over all possible tree graphs $\Gamma$ with $|\mathcal{E}_\Gamma|=k$ decorated by the external states in all possible ways (compatible with a colour-ordering) and summing over all orderings $\sigma$ of the radial locations of the vertices. Explicitly, one has
\be
\label{NkMHVamp}
    \mathcal{A}_n^{\text {N$^k$MHV}}
     = \delta^3\!\left(\sum_i \mathbf{q}_i\right)\,\sum_{\Gamma}\left(\prod_{e\in \mathcal{E}_\Gamma}\frac1{2K_e}\right)
     \sum_{\sigma}
     \left(\prod_{v\in V_\Gamma}\mathcal{V}_v(\sigma)\right)
     \left(\prod_{m=1}^{k+1}\frac{1}{D_{\sigma,m}}\right)\,,
\ee
where we emphasise again that the spinors used to represent propagators joining MHV vertices depend on the radial ordering of the vertices. It is also important to note that -- unlike the MHV formalism for flat space amplitudes -- graphs with bivalent MHV vertices must be included. Since there must be precisely $k+1$ vertices, irrespective of their valence, this only leads to a modest increase in the number of diagrams. However, it means there are non-vanishing $n$-particle N$^k$MHV amplitudes for all $n\geq k+2$, including N$^{n-2}$MHV amplitudes that have no external positive helicities.

\medskip

\begin{figure}[t!]
     \centering
     \includegraphics[width=0.7\textwidth]{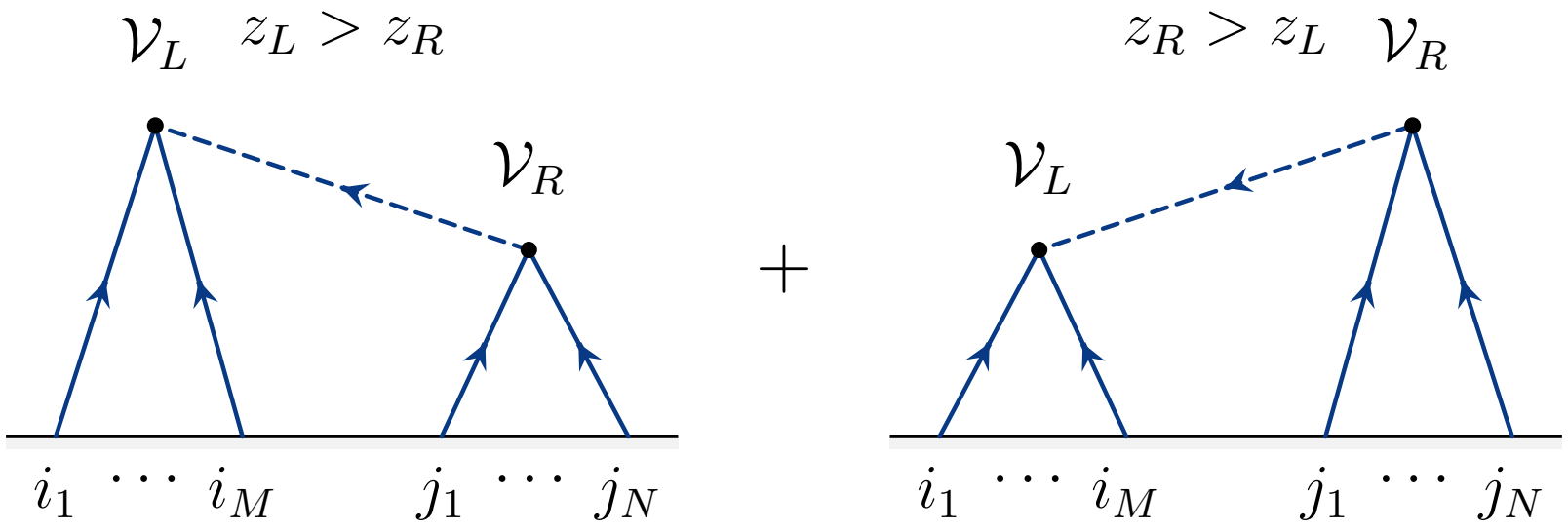}
     \caption{\emph{The NMHV amplitude has two contributions depending on the radial ordering of the MHV vertices. Each ordering corresponds to sewing with a different internal spinor associated to the momentum flowing through the propagator.}}
   \label{fig:NMHV}
 \end{figure}
 
Let us illustrate these rules by using them to compute the $n$-particle NMHV AdS amplitude. A diagram contributing to the NMHV amplitude must join exactly two MHV vertices $\mathcal{V}_L$ and $\mathcal{V}_R$ by a single propagator so there are only two possible radial orderings, shown in Figure~\ref{fig:NMHV}. Let 
\begin{equation}
    E_{L} = \sum_{i \in L} |\mathbf q_i|, \qquad     E_{R} = \sum_{i \in R} |\mathbf q_i|
\end{equation}
be the external energies flowing into each of the vertices. If we declare the left vertex to be our root, then the propagator carries 3-momentum 
$\mathbf k = -\sum_{i \in L} \mathbf q_i$ with $K = |\mathbf k|$. In the ordering $z_L>z_R$, we should use $|\kappa^+(\mathbf{k})\ra$ in both MHV vertices. The radial integrals contribute a factor $1/(E_L+K)$ associated to the left vertex and a factor $1/E$ associated to the right vertex. When the same tree graph (with the same root) has ordering $z_R>z_L$, we use $|\kappa^-(\mathbf{k})\ra$ in the MHV vertices. In this case the left vertex contributes a factor $1/E$ while the right vertex contributes a factor $1/(E_R+K)$. Both orderings contain a propagator factor $1/2K$. The total NMHV amplitude is thus
\begin{equation}   
\mathcal A_n^{\text{NMHV}}(\{\mathbf q_i\})
=\delta^3\!\left(\sum_{i=1}^n\mathbf{q}_i\right)\frac1E\,\sum_{L|R}\frac1{2K}
 \left[
 \frac{\mathcal V_L(\kappa^+)\mathcal V_R(\kappa^+)}{E_L+K}
 +\frac{\mathcal V_L(\kappa^-)\mathcal V_R(\kappa^-)}{E_R+K}
 \right]\,,
\end{equation}
where the sum is over ways to distribute the $n$ external states between the two vertices, compatible with the colour-ordering and allowing for bivalent vertices. In particular, the 3-particle NMHV amplitude (all three particles have negative helicity) is non-zero and is given by:
\begin{equation}
    \mathcal A_3^{\text{NMHV}}=\delta^3(\mathbf{q}_1+\mathbf{q}_2+\mathbf{q}_3)\frac{\la 1^+2^+\ra\la 2^+3^+\ra\la 3^+1^+\ra}{(E-2|\mathbf{q}_1|)(E-2|\mathbf{q}_2|)(E-2|\mathbf{q}_3|)}.
\end{equation}
This differs from the all-minus result of \cite{Maldacena:2011nz} in the denominator. The matching and cancellation of the folded poles needs the prescription of Section~\ref{sec:Back2Dirichlet} for Dirichlet boundary conditions.
\begin{figure}[t]
     \centering
     \includegraphics[width=0.7\textwidth]{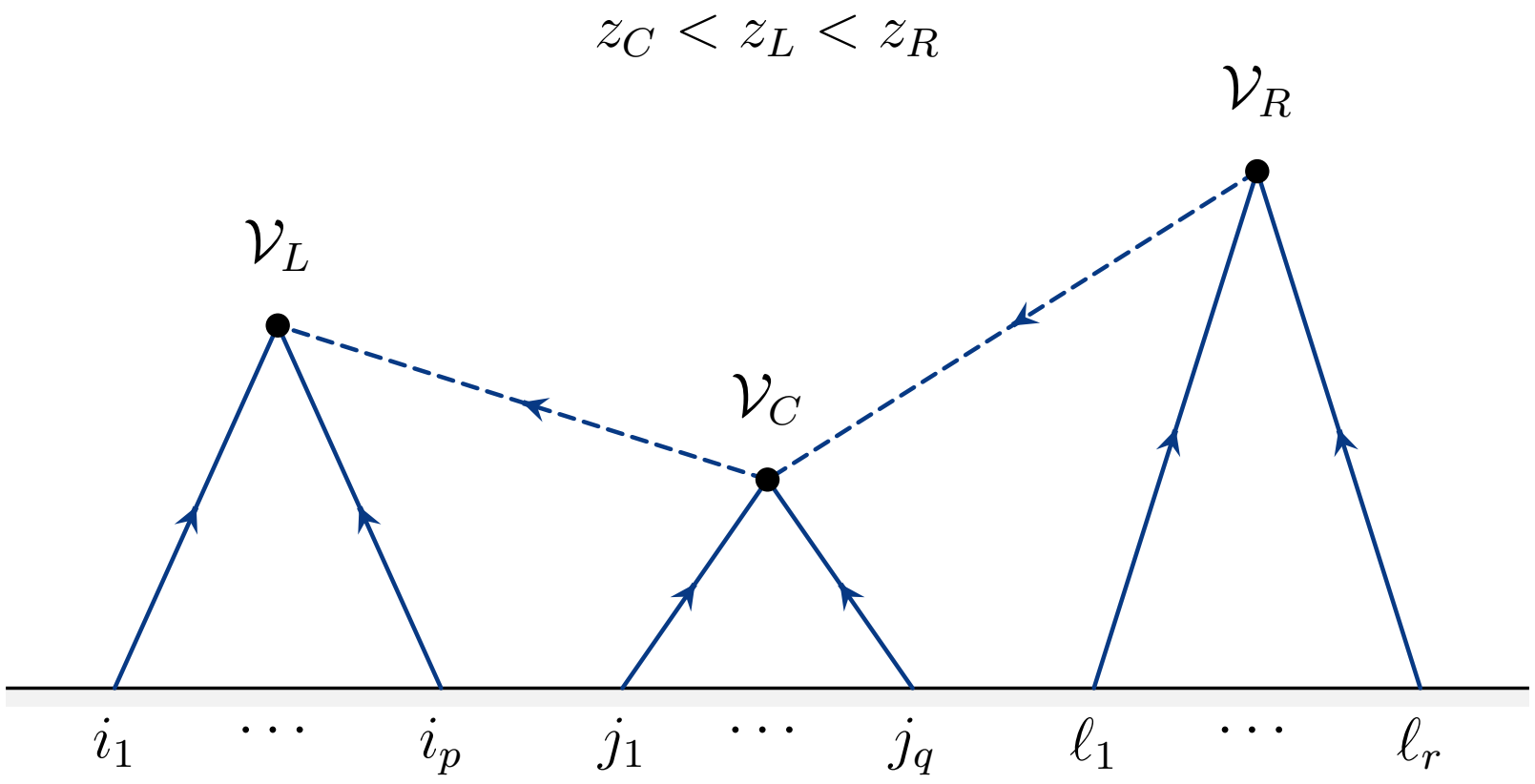}
     \caption{\emph{A diagram contributing to the N$^2$MHV amplitude, with the leftmost vertex taken to be the root.}}
   \label{fig:N2MHV}
 \end{figure}
As a further example, consider the diagram in Figure~\ref{fig:N2MHV} which contributes to the N$^2$MHV amplitude. We again choose vertex $L$ as the root, so the 3-momenta in the propagators are
\[
    \mathbf{k}_1 = -\sum_{i\in L}\mathbf{q}_i\,,\qquad
    \mathbf{k}_2 = +\sum_{j\in R}\mathbf{q}_j\,.
\]
With the radial ordering shown in the figure, this diagram contributes
\be
\label{N2MHV-diag}
\delta^3\!\left(\sum_{i=1}^n \mathbf{q}_i\right)
\sum_{L|C|R} \frac{1}{4K_1K_2} \left[\frac{\mathcal{V}_L(\kappa_1^+)}{E_L+E_R+K_1+K_2}\,\frac{\mathcal{V}_C(\kappa_1^+,\kappa_2^-)}{E}\,\frac{\mathcal{V}_R(\kappa_2^-)}{E_R+K_2}\right]\,,
\ee
where again the sum is over ways of partitioning the external states between the three vertices.

Let us stress again that the presence of partial energy poles is a generic feature of AdS amplitudes in any theory (at least in perturbation theory). What is remarkable here is that by using boundary conditions adapted to the self-dual theory, there are no partial energy poles in the MHV amplitude itself. It is this fact that allows us to treat them as vertices in MHV diagrams, with partial energy poles arising from integrals over the radial locations of the MHV vertices themselves. This would not be the case if one imposed Dirichlet boundary conditions on the gauge field and computed using standard AdS Feynman-Witten diagrams for Yang-Mills; there is no notion of an MHV diagram expansion for such boundary conditions.

\section{From MHV-YM correlators to Dirichlet YM correlators}
\label{sec:Back2Dirichlet}

Given boundary sources corresponding to regular solutions of the bulk equations of motion for the chiral action, we have seen that any N$^{k}$MHV AdS amplitude can be constructed by sewing together $k+1$ MHV vertices. This raises a natural question: can the Dirichlet correlators of ordinary Yang-Mills on AdS$_4$ be recovered from these chiral, MHV-YM building blocks?

In the chiral theory, we have seen that the appropriate non-linear boundary conditions fix some components $(a^+,b^-)$ corresponding to regular solutions of the chiral bulk equations. In Dirichlet Yang-Mills, one instead fixes the boundary value of the gauge field $A$ modulo gauge, but \textit{any} such configuration will lead to a regular solution, so we are setting both $a^+$ and $a^-$, without constraining $b$.

Ordinary Dirichlet Yang-Mills amplitudes with $n$ particles will include contact terms from the Chern-Simons term for $n=2,3$, which do not contribute to any higher-valence amplitudes. In the discussion below these contact terms are discarded.


Therefore, passing from chiral correlators $\mathcal A_n$ to ordinary tree-level Yang-Mills correlators $\mathcal A_n^D$ involves two steps:
\begin{enumerate}
    \item Mapping a set of linearised Dirichlet momentum eigenstates into the non-linear boundary phase space coordinates $a^-$ and $a^+$ -- in other words, inverting the boundary vertices.
    \item Performing a partial Legendre transform between $b^-$ and $a^-$, which introduces a bivalent boundary sewing vertex.
\end{enumerate}

For Step (1), take a set of linearised Dirichlet boundary data $\{a_{i\,\al \beta}\}$ with 3-momenta $\mathbf q_i$. Evaluating~\eqref{multi-pol} on the Dirichlet superposition
\begin{equation}
    a(0,\mathbf y) = \sum_i a_i e^{\im \mathbf q_i \cdot \mathbf y}
\end{equation}
and rescaling $a^{\pm} = \mp \frac{1}{\sqrt{2}\,k} P^{\pm}[a]$ produces $a^{\pm}[a]$ boundary data for colour-adjacent multi-particle sets. In particular, let $I=\{i_1,\ldots,i_m\}$ be such a set of external particle labels, and let $I_j=\{i_1,\ldots,i_j\}$ for $j=1,\ldots,m$ with $I_m\equiv I$. Then the resulting boundary data is
\begin{equation}
    a_{I}^{\pm}[a] = \mp \frac{1}{\sqrt{2}\,k_I}\,\frac{\prod_{i \in I} a_{i\,\al \beta}\, \kappa_{I}^{\pm\,\alpha}\,\kappa_{I}^{\pm\,\beta}}{\prod_{j = 1}^{|I|-1} \im\, \mathbf{q}_{I_j\, \al\beta}\,\kappa^{\pm\, \al}_{I}\,\kappa^{\pm\,\beta}_{I}}\,,
\end{equation}
where $\mathbf q_{I_j} =\sum_{l=1}^j \mathbf q_{i_l}$, $k_I=|\mathbf{q}_I|$, and $\kappa^{\pm\,\alpha}_{I}$ is the spinor associated to $p^{\pm}(\mathbf{q}_I)$. These combine to give an effective boundary insertion in the chiral theory
\begin{equation}
\label{eq:currents}
    X_I = a_{I}^{+}[a]\, a^{+}(\mathbf q_I) - \frac{4\,k_I^2}{\rg^2}\, a_{I}^{-}[a]\, b^{-}(\mathbf q_I)\,,
\end{equation}
which can be viewed as a multi-particle boundary merger feeding into the chiral AdS amplitudes $\mathcal A_n$, where $a^+(\mathbf q), b^-(\mathbf q)$ are appropriately normalised positive- and negative-helicity insertions into the chiral correlators. For single-particle insertions, helicities are preserved, but for multi-particle mergers, the helicities mix. 

\begin{figure}[h!]
    \centering
    \includegraphics[width=0.75\textwidth]{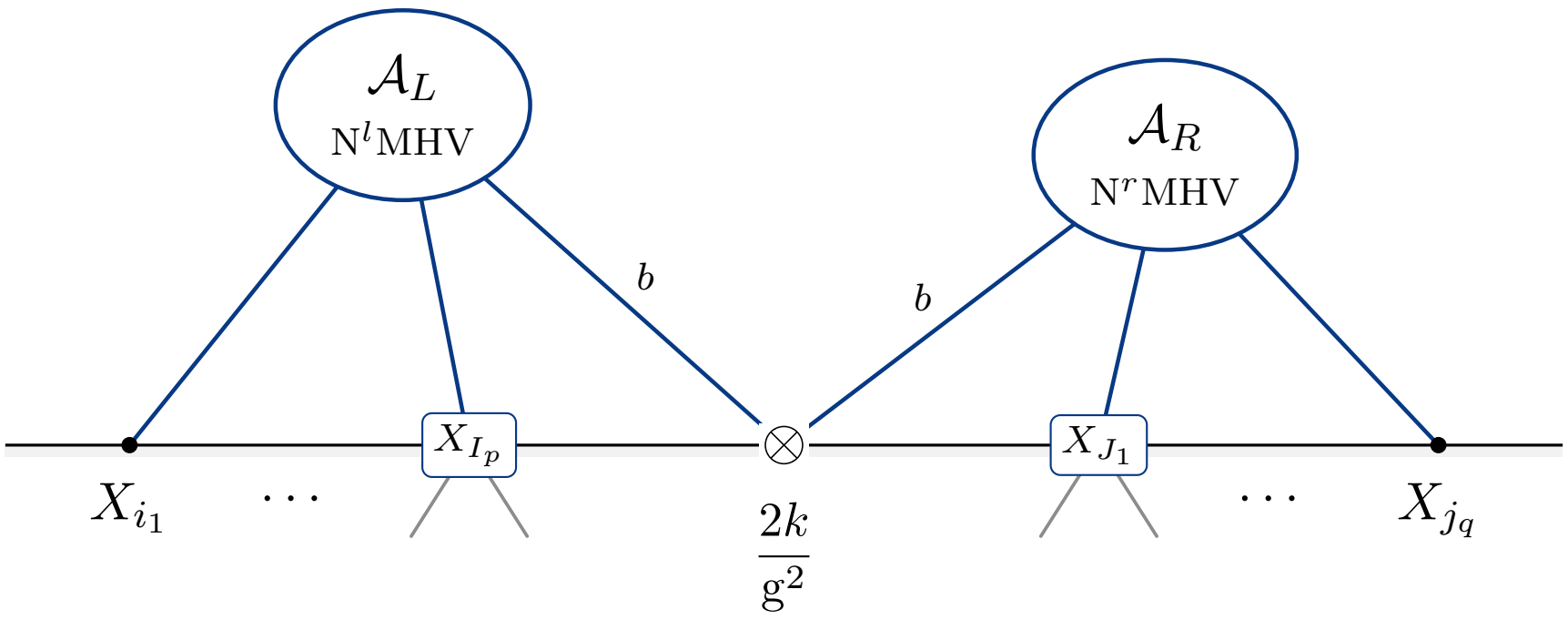}
    \caption{\emph{A single boundary sewing vertex $\otimes$ with factor $2k/\mathrm{g}^2$ joining two chiral correlators $\mathcal{A}_L$ ($\mathrm{N}^{l}\mathrm{MHV}$) and $\mathcal{A}_R$ ($\mathrm{N}^{r}\mathrm{MHV}$) along two internal $b$-legs, with both single-particle ($X_{i_1}, X_{j_q}$) and multi-particle merged ($X_{I_p}, X_{J_1}$) Dirichlet insertions on the boundary.}}
    \label{fig:ym_dirichlet_sewing}
\end{figure}

Step (2) is familiar from the literature in going from so-called `transparent' boundary conditions to regular Dirichlet boundary conditions for a scalar field on AdS$_4$~\cite{Arkani-Hamed:2017fdk,Donath:2024inout}. This introduces a sewing vertex 
\begin{equation}\label{b-sewing}
    \otimes: +2 k/\rg^2 =: S(\mathbf q)
\end{equation}
which may connect two internal $b^-$ insertions of opposite momenta $\pm \mathbf q$, with $k = |\mathbf q|$. Therefore, $\otimes$ joins two chiral amplitudes $\mathcal A_L$ and $\mathcal A_R$ of degrees N$^{l}$MHV and N$^{r}$MHV, as illustrated in Figure~\ref{fig:ym_dirichlet_sewing}. Since they join to the boundary via $b$-legs, an N$^{k}$MHV correlator may be involved in at most $k+2$ boundary sewings.

\medskip

\begin{figure}[h!]
    \centering
    \includegraphics[width=0.85\textwidth]{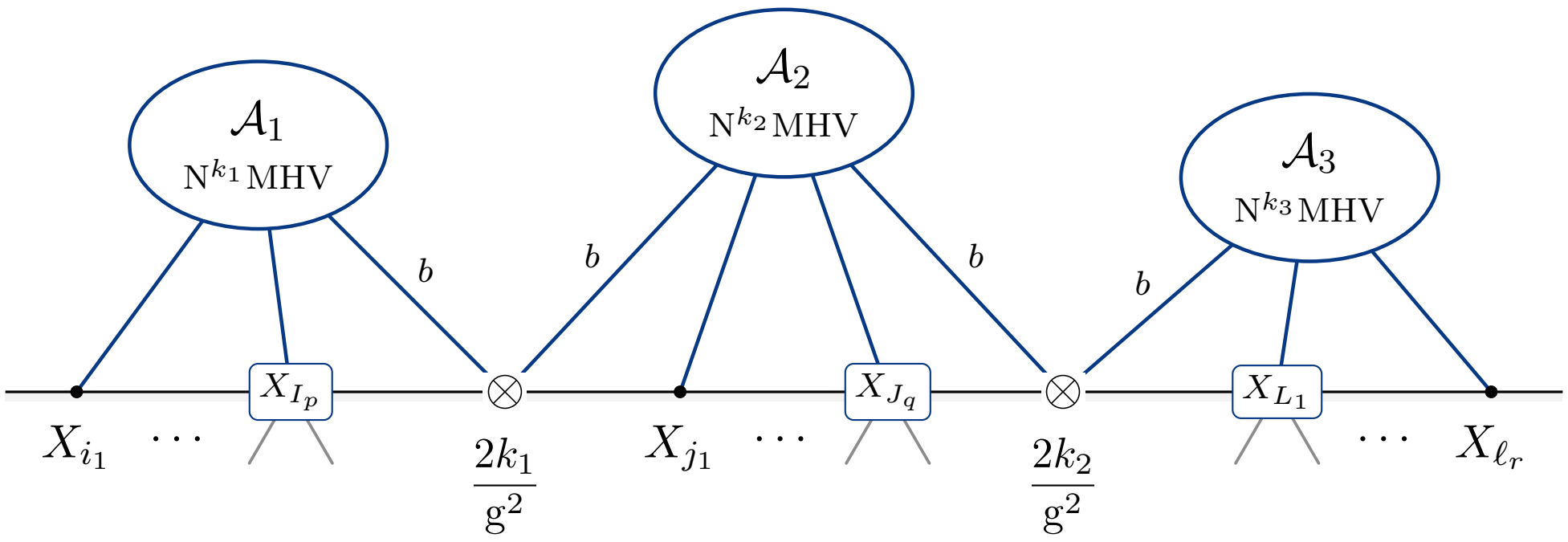}
    \caption{\emph{General tree-level Dirichlet sewing diagram: chiral $\mathrm{N}^{k_v}\mathrm{MHV}$ correlators $\mathcal{A}_v$ are joined into a planar tree by bivalent boundary sewing vertices $\otimes$ connecting pairs of internal $b$-legs, with external Dirichlet states entering via single-particle or multi-particle boundary insertions $X_I$.}}
    \label{fig:ym_general_sewing}
\end{figure}

So, starting with the AdS amplitudes of the chiral theory, Dirichlet amplitudes are obtained by summing over all ways that the chiral amplitudes can be put together using the multi-particle boundary merger \eqref{eq:currents} and the sewing operation \eqref{b-sewing} between internal $b$ insertions. This is illustrated for a single boundary sewing vertex in Figure~\ref{fig:ym_dirichlet_sewing}, and schematically in the general case in Figure~\ref{fig:ym_general_sewing}.

This leads to a simple recursive algorithm. Explicitly, at four points, this recursion becomes
\be
\begin{aligned}
  \mathcal A_4^D={}& \mathcal A_4(X_1,X_2,X_3,X_4)\\
 &+S(\mathbf q_{12})\, \mathcal A_3(X_1,X_2,b^-(-\mathbf q_{12}))\,
                     \mathcal A_3(b^-(\mathbf q_{12}),X_3,X_4)\\
 &+S(\mathbf q_{23})\, \mathcal A_3(X_2,X_3,b^-(-\mathbf q_{23}))\,
                     \mathcal A_3(b^-(\mathbf q_{23}),X_4,X_1)\\
 &+\sum_{i=1}^4 \mathcal A_3(X_{i,i+1},X_{i+2},X_{i+3})\\
 &-\sum_{i=1}^4 \mathcal A_2(X_i,X_{i+1,i+2,i+3})
       - \mathcal A_2(X_{12},X_{34})- \mathcal A_2(X_{23},X_{41}),
\label{eq:sewing-four-point}
\end{aligned}
\ee
where each multi-label $X_I$ carries both its $a^+$ and $b^-$ components. The more positive-helicity Dirichlet legs one chooses, the more of the terms in the recursion vanish by the vanishing of the corresponding chiral correlators. For instance, the four-point all-$+$ Dirichlet correlator only involves the final two merge terms 
\begin{equation}
    \mathcal A_4^D(1^+,2^+,3^+,4^+) = -\mathcal A_2(X_{12}, X_{34}) - \mathcal A_2(X_{23}, X_{41}).
\end{equation}
Unlike the chiral theory, Dirichlet Yang-Mills on AdS$_4$ (ignoring the boundary Chern-Simons term, which does not contribute for $n \geq 4$) is parity-symmetric, so mostly-negative correlators are just as simple to obtain as mostly-positive correlators, by conjugating the helicity-inverted amplitude.

Beyond the analytic justification given above, we have checked these rules numerically up to 12 external particles in all helicity configurations. Concluding, we get a concise algorithm for computing any Dirichlet correlator in AdS$_4$ using the chiral building blocks, and similar rules can be derived for any choice of boundary conditions of ordinary Yang-Mills, such as those in~\cite{Heuveline:2026knw}.

\medskip

\acknowledgments

TA is supported by a Royal Society University Research Fellowship, the Simons Collaboration on Celestial Holography CH-00001550-11, the ERC Consolidator/UKRI Frontier grant TwistorQFT EP/Z000157/1 and the STFC consolidated grant ST/X000494/1. JO is supported by STFC grant ST/Y509127/1, the Cultuurfondsbeurs (ref 5157191) and  the Fundatie van Renswoude (ref AV20230040). DS is supported by the Simons Collaboration on Celestial Holography and by STFC Consolidated Grant UKRI4224. IS is supported by an STFC studentship.

\medskip

\bibliographystyle{JHEP}
\bibliography{AdS}

\providecommand{\href}[2]{#2}\begingroup\raggedright\begin{thebibliography}{10}

\bibitem{Parke:1986gb}
S.J.~Parke and T.R.~Taylor, \emph{{An Amplitude for $n$ Gluon Scattering}},
  \href{https://doi.org/10.1103/PhysRevLett.56.2459}{\emph{Phys. Rev. Lett.}
  {\bfseries 56} (1986) 2459}.

\bibitem{Raju:2012zs}
S.~Raju, \emph{{Four Point Functions of the Stress Tensor and Conserved
  Currents in AdS$_4$/CFT$_3$}},
  \href{https://doi.org/10.1103/PhysRevD.85.126008}{\emph{Phys. Rev. D}
  {\bfseries 85} (2012) 126008}
  [\href{https://arxiv.org/abs/1201.6452}{{\ttfamily 1201.6452}}].

\bibitem{Arkani-Hamed:2015bza}
N.~Arkani-Hamed and J.~Maldacena, \emph{{Cosmological Collider Physics}},
  \href{https://arxiv.org/abs/1503.08043}{{\ttfamily 1503.08043}}.

\bibitem{Arkani-Hamed:2018kmz}
N.~Arkani-Hamed, D.~Baumann, H.~Lee and G.L.~Pimentel, \emph{{The Cosmological
  Bootstrap: Inflationary Correlators from Symmetries and Singularities}},
  \href{https://doi.org/10.1007/JHEP04(2020)105}{\emph{JHEP} {\bfseries 04}
  (2020) 105} [\href{https://arxiv.org/abs/1811.00024}{{\ttfamily
  1811.00024}}].

\bibitem{Raju:2010by}
S.~Raju, \emph{{BCFW for Witten Diagrams}},
  \href{https://doi.org/10.1103/PhysRevLett.106.091601}{\emph{Phys. Rev. Lett.}
  {\bfseries 106} (2011) 091601}
  [\href{https://arxiv.org/abs/1011.0780}{{\ttfamily 1011.0780}}].

\bibitem{Raju:2012zr}
S.~Raju, \emph{{New Recursion Relations and a Flat Space Limit for AdS/CFT
  Correlators}}, \href{https://doi.org/10.1103/PhysRevD.85.126009}{\emph{Phys.
  Rev. D} {\bfseries 85} (2012) 126009}
  [\href{https://arxiv.org/abs/1201.6449}{{\ttfamily 1201.6449}}].

\bibitem{Farrow:2018yni}
J.A.~Farrow, A.E.~Lipstein and P.~McFadden, \emph{{Double copy structure of CFT
  correlators}}, \href{https://doi.org/10.1007/JHEP02(2019)130}{\emph{JHEP}
  {\bfseries 02} (2019) 130}
  [\href{https://arxiv.org/abs/1812.11129}{{\ttfamily 1812.11129}}].

\bibitem{Lipstein:2019mpu}
A.E.~Lipstein and P.~McFadden, \emph{{Double copy structure and the flat space
  limit of conformal correlators in even dimensions}},
  \href{https://doi.org/10.1103/PhysRevD.101.125006}{\emph{Phys. Rev. D}
  {\bfseries 101} (2020) 125006}
  [\href{https://arxiv.org/abs/1912.10046}{{\ttfamily 1912.10046}}].

\bibitem{Armstrong:2020woi}
C.~Armstrong, A.E.~Lipstein and J.~Mei, \emph{{Color/kinematics duality in
  AdS$_{4}$}}, \href{https://doi.org/10.1007/JHEP02(2021)194}{\emph{JHEP}
  {\bfseries 02} (2021) 194}
  [\href{https://arxiv.org/abs/2012.02059}{{\ttfamily 2012.02059}}].

\bibitem{Alday:2021odx}
L.F.~Alday, C.~Behan, P.~Ferrero and X.~Zhou, \emph{{Gluon Scattering in AdS
  from CFT}}, \href{https://doi.org/10.1007/JHEP06(2021)020}{\emph{JHEP}
  {\bfseries 06} (2021) 020}
  [\href{https://arxiv.org/abs/2103.15830}{{\ttfamily 2103.15830}}].

\bibitem{Zhou:2021gnu}
X.~Zhou, \emph{{Double Copy Relation in AdS Space}},
  \href{https://doi.org/10.1103/PhysRevLett.127.141601}{\emph{Phys. Rev. Lett.}
  {\bfseries 127} (2021) 141601}
  [\href{https://arxiv.org/abs/2106.07651}{{\ttfamily 2106.07651}}].

\bibitem{Diwakar:2021juk}
P.~Diwakar, A.~Herderschee, R.~Roiban and F.~Teng, \emph{{BCJ amplitude
  relations for Anti-de Sitter boundary correlators in embedding space}},
  \href{https://doi.org/10.1007/JHEP10(2021)141}{\emph{JHEP} {\bfseries 10}
  (2021) 141} [\href{https://arxiv.org/abs/2106.10822}{{\ttfamily
  2106.10822}}].

\bibitem{Alday:2022lkk}
L.F.~Alday, V.~Gon{\c{c}}alves and X.~Zhou, \emph{{Supersymmetric Five-Point
  Gluon Amplitudes in AdS Space}},
  \href{https://doi.org/10.1103/PhysRevLett.128.161601}{\emph{Phys. Rev. Lett.}
  {\bfseries 128} (2022) 161601}
  [\href{https://arxiv.org/abs/2201.04422}{{\ttfamily 2201.04422}}].

\bibitem{Herderschee:2022ntr}
A.~Herderschee, R.~Roiban and F.~Teng, \emph{{On the differential
  representation and color-kinematics duality of AdS boundary correlators}},
  \href{https://doi.org/10.1007/JHEP05(2022)026}{\emph{JHEP} {\bfseries 05}
  (2022) 026} [\href{https://arxiv.org/abs/2201.05067}{{\ttfamily
  2201.05067}}].

\bibitem{Cheung:2022pdk}
C.~Cheung, J.~Parra-Martinez and A.~Sivaramakrishnan, \emph{{On-shell
  correlators and color-kinematics duality in curved symmetric spacetimes}},
  \href{https://doi.org/10.1007/JHEP05(2022)027}{\emph{JHEP} {\bfseries 05}
  (2022) 027} [\href{https://arxiv.org/abs/2201.05147}{{\ttfamily
  2201.05147}}].

\bibitem{Drummond:2022dxd}
J.M.~Drummond, R.~Glew and M.~Santagata, \emph{{Bern-Carrasco-Johansson
  relations in AdS5{\texttimes}S3 and the double-trace spectrum of super
  gluons}}, \href{https://doi.org/10.1103/PhysRevD.107.L081901}{\emph{Phys.
  Rev. D} {\bfseries 107} (2023) L081901}
  [\href{https://arxiv.org/abs/2202.09837}{{\ttfamily 2202.09837}}].

\bibitem{Lee:2022fgr}
H.~Lee and X.~Wang, \emph{{Cosmological double-copy relations}},
  \href{https://doi.org/10.1103/PhysRevD.108.L061702}{\emph{Phys. Rev. D}
  {\bfseries 108} (2023) L061702}
  [\href{https://arxiv.org/abs/2212.11282}{{\ttfamily 2212.11282}}].

\bibitem{Mei:2023jkb}
J.~Mei, \emph{{Amplitude Bootstrap in (Anti) de Sitter Space And The Four-Point
  Graviton from Double Copy}},
  \href{https://arxiv.org/abs/2305.13894}{{\ttfamily 2305.13894}}.

\bibitem{Liang:2023zxo}
Q.~Liang and S.~Nagy, \emph{{Convolutional double copy in (anti) de Sitter
  space}}, \href{https://doi.org/10.1007/JHEP04(2024)139}{\emph{JHEP}
  {\bfseries 04} (2024) 139}
  [\href{https://arxiv.org/abs/2311.14319}{{\ttfamily 2311.14319}}].

\bibitem{CarrilloGonzalez:2026phk}
M.~Carrillo~Gonz{\'a}lez, \emph{{Color-Kinematics Duality and the Double Copy
  in Curved Spacetimes}},  \href{https://arxiv.org/abs/2608.23686}{{\ttfamily
  2608.23686}}.

\bibitem{Chowdhury:2024wwe}
C.~Chowdhury, A.~Lipstein, J.~Mei and Y.~Mo, \emph{{Soft limits of gluon and
  graviton correlators in Anti-de Sitter space}},
  \href{https://doi.org/10.1007/JHEP10(2024)070}{\emph{JHEP} {\bfseries 10}
  (2024) 070} [\href{https://arxiv.org/abs/2407.16052}{{\ttfamily
  2407.16052}}].

\bibitem{Benincasa:2020aoj}
P.~Benincasa, A.J.~McLeod and C.~Vergu, \emph{{Steinmann Relations and the
  Wavefunction of the Universe}},
  \href{https://doi.org/10.1103/PhysRevD.102.125004}{\emph{Phys. Rev. D}
  {\bfseries 102} (2020) 125004}
  [\href{https://arxiv.org/abs/2009.03047}{{\ttfamily 2009.03047}}].

\bibitem{He:2026bwn}
S.~He, J.~Mei and Y.~Mo, \emph{{From cosmological cuts to Yang-Mills
  wavefunctions in de Sitter space}},
  \href{https://doi.org/10.1007/JHEP11(2026)250}{\emph{JHEP} {\bfseries 11}
  (2026) 250} [\href{https://arxiv.org/abs/2606.25878}{{\ttfamily
  2606.25878}}].

\bibitem{Maldacena:2011nz}
J.M.~Maldacena and G.L.~Pimentel, \emph{{On graviton non-Gaussianities during
  inflation}}, \href{https://doi.org/10.1007/JHEP09(2011)045}{\emph{JHEP}
  {\bfseries 09} (2011) 045} [\href{https://arxiv.org/abs/1104.2846}{{\ttfamily
  1104.2846}}].

\bibitem{Adamo:2013tja}
T.~Adamo and L.~Mason, \emph{{Conformal and Einstein gravity from twistor
  actions}}, \href{https://doi.org/10.1088/0264-9381/31/4/045014}{\emph{Class.
  Quant. Grav.} {\bfseries 31} (2014) 045014}
  [\href{https://arxiv.org/abs/1307.5043}{{\ttfamily 1307.5043}}].

\bibitem{Adamo:2015ina}
T.~Adamo, \emph{{Gravity with a cosmological constant from rational curves}},
  \href{https://doi.org/10.1007/JHEP11(2015)098}{\emph{JHEP} {\bfseries 11}
  (2015) 098} [\href{https://arxiv.org/abs/1508.02554}{{\ttfamily
  1508.02554}}].

\bibitem{Nagaraj:2018nxq}
B.~Nagaraj and D.~Ponomarev, \emph{{Spinor-Helicity Formalism for Massless
  Fields in AdS$_4$}},
  \href{https://doi.org/10.1103/PhysRevLett.122.101602}{\emph{Phys. Rev. Lett.}
  {\bfseries 122} (2019) 101602}
  [\href{https://arxiv.org/abs/1811.08438}{{\ttfamily 1811.08438}}].

\bibitem{Arkani-Hamed:2017fdk}
N.~Arkani-Hamed, P.~Benincasa and A.~Postnikov, \emph{{Cosmological Polytopes
  and the Wavefunction of the Universe}},
  \href{https://arxiv.org/abs/1709.02813}{{\ttfamily 1709.02813}}.

\bibitem{Baumann:2020dch}
D.~Baumann, C.~Duaso~Pueyo, A.~Joyce, H.~Lee and G.L.~Pimentel, \emph{{The
  Cosmological Bootstrap: Spinning Correlators from Symmetries and
  Factorization}},
  \href{https://doi.org/10.21468/SciPostPhys.11.3.071}{\emph{SciPost Phys.}
  {\bfseries 11} (2021) 071}
  [\href{https://arxiv.org/abs/2005.04234}{{\ttfamily 2005.04234}}].

\bibitem{Baumann:2024ttn}
D.~Baumann, G.~Mathys, G.L.~Pimentel and F.~Rost, \emph{{A new twist on
  spinning (A)dS correlators}},
  \href{https://doi.org/10.1007/JHEP01(2025)202}{\emph{JHEP} {\bfseries 01}
  (2025) 202} [\href{https://arxiv.org/abs/2408.02727}{{\ttfamily
  2408.02727}}].

\bibitem{CarrilloGonzalez:2025qjk}
M.~Carrillo~Gonz{\'a}lez and T.~Keseman, \emph{{Spinning boundary correlators
  from (A)dS$_{4}$ twistors}},
  \href{https://doi.org/10.1007/JHEP03(2026)131}{\emph{JHEP} {\bfseries 03}
  (2026) 131} [\href{https://arxiv.org/abs/2510.00096}{{\ttfamily
  2510.00096}}].

\bibitem{Bala:2026hdm}
A.~Bala, S.~Jain, D.K.~S. and A.A.~Rao, \emph{{The $\mathcal{N}=1$
  Super-Grassmannian for CFT$_3$ and a Foray on AdS and Cosmological
  Correlators}},  \href{https://arxiv.org/abs/2604.07446}{{\ttfamily
  2604.07446}}.

\bibitem{Bala:2026bdx}
A.~Bala, S.~Jain, D.K.~S. and A.A.~Rao, \emph{{Super-Grassmannians for
  $\mathcal{N}=2$ to $4$ SCFT$_3$: From AdS$_4$ Correlators to $\mathcal{N}=4$
  SYM scattering Amplitudes}},
  \href{https://arxiv.org/abs/2604.07503}{{\ttfamily 2604.07503}}.

\bibitem{Bala:2026lvw}
A.~Bala, S.~Jain and V.~Singh, \emph{{A Cosmological BCFW Bridge and Its
  Canonical Geometry}},  \href{https://arxiv.org/abs/2606.25032}{{\ttfamily
  2606.25032}}.

\bibitem{Bala:2026jsj}
A.~Bala, S.~Jain and D.~Mazumdar, \emph{{Cosmological Correlators from
  Generating Potentials and Projective Geometry}},
  \href{https://arxiv.org/abs/2610.08915}{{\ttfamily 2610.08915}}.

\bibitem{Arundine:2026fbr}
M.~Arundine, D.~Baumann, M.H.G.~Lee, G.L.~Pimentel and F.~Rost, \emph{{The
  Cosmological Grassmannian}},
  \href{https://arxiv.org/abs/2602.07117}{{\ttfamily 2602.07117}}.

\bibitem{Arundine:2026myr}
M.~Arundine and G.L.~Pimentel, \emph{{Cosmological collider in the
  Grassmannian}}, \href{https://doi.org/10.1007/JHEP11(2026)175}{\emph{JHEP}
  {\bfseries 11} (2026) 175}
  [\href{https://arxiv.org/abs/2605.21581}{{\ttfamily 2605.21581}}].

\bibitem{Gomez:2026yno}
H.~Gomez, R.~Lipinski~Jusinskas, A.~Lipstein and C.~Lopez-Arcos, \emph{{On the
  amplitude expansion of gluon correlators in $\textrm{AdS}_4$}},
  \href{https://arxiv.org/abs/2606.23776}{{\ttfamily 2606.23776}}.

\bibitem{Skvortsov:2026dru}
E.~Skvortsov and R.~Van~Dongen, \emph{{Dirichlet, Neumann, Mixed and self-dual
  holography: (self-dual) Yang--Mills theory II}},
  \href{https://arxiv.org/abs/2606.26302}{{\ttfamily 2606.26302}}.

\bibitem{Skvortsov:2026gtq}
E.~Skvortsov and R.~Van~Dongen, \emph{{Dirichlet, Neumann, Mixed and self-dual
  holography: (self-dual) Yang-Mills theory}},
  \href{https://arxiv.org/abs/2602.21658}{{\ttfamily 2602.21658}}.

\bibitem{Heuveline:2026knw}
S.~Heuveline, R.~Ruzziconi, A.~Sheta and A.~Strominger, \emph{{Self-Dual
  Yang-Mills in AdS$_4$}},  \href{https://arxiv.org/abs/2608.27731}{{\ttfamily
  2608.27731}}.

\bibitem{Gomez:2026wqt}
H.~Gomez, R.~Lipinski~Jusinskas, A.~Lipstein and C.~Lopez-Arcos,
  \emph{{All-multiplicity $\textrm{AdS}_4$ correlators in the self-dual
  sector}},  \href{https://arxiv.org/abs/2610.32957}{{\ttfamily 2610.32957}}.

\bibitem{Ward:1977ta}
R.S.~Ward, \emph{{On Selfdual gauge fields}},
  \href{https://doi.org/10.1016/0375-9601(77)90842-8}{\emph{Phys. Lett. A}
  {\bfseries 61} (1977) 81}.

\bibitem{Belavin:1978pa}
A.A.~Belavin and V.E.~Zakharov, \emph{{Yang-Mills Equations as Inverse
  Scattering Problem}},
  \href{https://doi.org/10.1016/0370-2693(78)90170-3}{\emph{Phys. Lett. B}
  {\bfseries 73} (1978) 53}.

\bibitem{Guevara:2026qzd}
A.~Guevara, A.~Lupsasca, D.~Skinner, A.~Strominger and K.~Weil,
  \emph{{Single-minus gluon tree amplitudes are nonzero}},
  \href{https://arxiv.org/abs/2602.12176}{{\ttfamily 2602.12176}}.

\bibitem{Chalmers:1996rq}
G.~Chalmers and W.~Siegel, \emph{{The Selfdual sector of QCD amplitudes}},
  \href{https://doi.org/10.1103/PhysRevD.54.7628}{\emph{Phys. Rev. D}
  {\bfseries 54} (1996) 7628}
  [\href{https://arxiv.org/abs/hep-th/9606061}{{\ttfamily hep-th/9606061}}].

\bibitem{Mason:2005zm}
L.J.~Mason, \emph{{Twistor actions for non-self-dual fields: A Derivation of
  twistor-string theory}},
  \href{https://doi.org/10.1088/1126-6708/2005/10/009}{\emph{JHEP} {\bfseries
  10} (2005) 009} [\href{https://arxiv.org/abs/hep-th/0507269}{{\ttfamily
  hep-th/0507269}}].

\bibitem{Boels:2007qn}
R.~Boels, L.J.~Mason and D.~Skinner, \emph{{From twistor actions to MHV
  diagrams}}, \href{https://doi.org/10.1016/j.physletb.2007.02.058}{\emph{Phys.
  Lett. B} {\bfseries 648} (2007) 90}
  [\href{https://arxiv.org/abs/hep-th/0702035}{{\ttfamily hep-th/0702035}}].

\bibitem{Adamo:2011cb}
T.~Adamo and L.~Mason, \emph{{MHV diagrams in twistor space and the twistor
  action}}, \href{https://doi.org/10.1103/PhysRevD.86.065019}{\emph{Phys. Rev.
  D} {\bfseries 86} (2012) 065019}
  [\href{https://arxiv.org/abs/1103.1352}{{\ttfamily 1103.1352}}].

\bibitem{Gorsky:2005sf}
A.~Gorsky and A.~Rosly, \emph{{From Yang-Mills Lagrangian to MHV diagrams}},
  \href{https://doi.org/10.1088/1126-6708/2006/01/101}{\emph{JHEP} {\bfseries
  01} (2006) 101} [\href{https://arxiv.org/abs/hep-th/0510111}{{\ttfamily
  hep-th/0510111}}].

\bibitem{Mansfield:2005yd}
P.~Mansfield, \emph{{The Lagrangian origin of MHV rules}},
  \href{https://doi.org/10.1088/1126-6708/2006/03/037}{\emph{JHEP} {\bfseries
  03} (2006) 037} [\href{https://arxiv.org/abs/hep-th/0511264}{{\ttfamily
  hep-th/0511264}}].

\bibitem{Cachazo:2004kj}
F.~Cachazo, P.~Svrcek and E.~Witten, \emph{{MHV vertices and tree amplitudes in
  gauge theory}},
  \href{https://doi.org/10.1088/1126-6708/2004/09/006}{\emph{JHEP} {\bfseries
  09} (2004) 006} [\href{https://arxiv.org/abs/hep-th/0403047}{{\ttfamily
  hep-th/0403047}}].

\bibitem{Brandhuber:2004yw}
A.~Brandhuber, B.J.~Spence and G.~Travaglini, \emph{{One-loop gauge theory
  amplitudes in N=4 super Yang-Mills from MHV vertices}},
  \href{https://doi.org/10.1016/j.nuclphysb.2004.11.023}{\emph{Nucl. Phys. B}
  {\bfseries 706} (2005) 150}
  [\href{https://arxiv.org/abs/hep-th/0407214}{{\ttfamily hep-th/0407214}}].

\bibitem{Armstrong:2023phb}
C.~Armstrong, H.~Goodhew, A.~Lipstein and J.~Mei, \emph{{Graviton trispectrum
  from gluons}}, \href{https://doi.org/10.1007/JHEP08(2023)206}{\emph{JHEP}
  {\bfseries 08} (2023) 206}
  [\href{https://arxiv.org/abs/2304.07206}{{\ttfamily 2304.07206}}].

\bibitem{Witten:2003ya}
E.~Witten, \emph{{SL(2,Z) action on three-dimensional conformal field theories
  with Abelian symmetry}},  in \emph{{From Fields to Strings: Circumnavigating
  Theoretical Physics: A Conference in Tribute to Ian Kogan}}, pp.~1173--1200,
  7, 2003 [\href{https://arxiv.org/abs/hep-th/0307041}{{\ttfamily
  hep-th/0307041}}].

\bibitem{Closset:2012vp}
C.~Closset, T.T.~Dumitrescu, G.~Festuccia, Z.~Komargodski and N.~Seiberg,
  \emph{{Comments on Chern-Simons Contact Terms in Three Dimensions}},
  \href{https://doi.org/10.1007/JHEP09(2012)091}{\emph{JHEP} {\bfseries 09}
  (2012) 091} [\href{https://arxiv.org/abs/1206.5218}{{\ttfamily 1206.5218}}].

\bibitem{Maldacena:2002vr}
J.M.~Maldacena, \emph{{Non-Gaussian features of primordial fluctuations in
  single field inflationary models}},
  \href{https://doi.org/10.1088/1126-6708/2003/05/013}{\emph{JHEP} {\bfseries
  05} (2003) 013} [\href{https://arxiv.org/abs/astro-ph/0210603}{{\ttfamily
  astro-ph/0210603}}].

\bibitem{He:2026aow}
S.~He, J.~Mei and Y.~Mo, \emph{{All-plus Yang--Mills and gravity wavefunctions
  in de Sitter space}},  \href{https://arxiv.org/abs/2610.34261}{{\ttfamily
  2610.34261}}.

\bibitem{AtiyahPatodiSinger1975}
M.F.~Atiyah, V.K.~Patodi and I.M.~Singer, \emph{Spectral asymmetry and
  {R}iemannian geometry. {I}},
  \href{https://doi.org/10.1017/S0305004100049410}{\emph{Mathematical
  Proceedings of the Cambridge Philosophical Society} {\bfseries 77} (1975)
  43}.

\bibitem{Adamo:2027toappear}
T.~Adamo, J.~Opreij, D.~Skinner and I.~Surubaru, \emph{{The MHV formalism in
  AdS from twistor space}}, {\emph{To Appear} (2027) }.

\bibitem{Huang:2026}
Y.-t.~Huang, C.-K.~Kuo, Y.~Liu and J.~Mei, \emph{{A Self-Dual Expansion for
  Yang-Mills Wavefunctions}}, {\emph{To Appear} (2026) }.

\bibitem{Melville:2021lst}
S.~Melville and E.~Pajer, \emph{{Cosmological Cutting Rules}},
  \href{https://doi.org/10.1007/JHEP05(2021)249}{\emph{JHEP} {\bfseries 05}
  (2021) 249} [\href{https://arxiv.org/abs/2103.09832}{{\ttfamily
  2103.09832}}].

\bibitem{Goodhew:2021oqg}
H.~Goodhew, S.~Jazayeri, M.H.G.~Lee and E.~Pajer, \emph{{Cutting cosmological
  correlators}},
  \href{https://doi.org/10.1088/1475-7516/2021/08/003}{\emph{JCAP} {\bfseries
  08} (2021) 003} [\href{https://arxiv.org/abs/2104.06587}{{\ttfamily
  2104.06587}}].

\bibitem{Donath:2024inout}
Y.~Donath and E.~Pajer, \emph{{The In-Out Formalism for In-In Correlators}},
  \href{https://doi.org/10.1007/JHEP07(2024)064}{\emph{JHEP} {\bfseries 07}
  (2024) 064} [\href{https://arxiv.org/abs/2402.05999}{{\ttfamily
  2402.05999}}].

\end{thebibliography}\endgroup
\end{document}